\documentclass{article}

\usepackage[utf8]{inputenc}
\usepackage[T1]{fontenc}

\PassOptionsToPackage{table, dvipsnames}{xcolor}
\usepackage{xcolor}

\PassOptionsToPackage{colorlinks=true, citecolor=blue, linkcolor=blue, urlcolor=black}{hyperref}

\usepackage{arxiv}
\usepackage[utf8]{inputenc}
\usepackage[T1]{fontenc}
\usepackage{url}
\usepackage{booktabs}
\usepackage{nicefrac}
\usepackage{microtype}
\usepackage{lipsum}
\usepackage{graphicx}
\usepackage{natbib}
\usepackage{doi}
\usepackage{algorithm}
\usepackage{algpseudocode}%
\usepackage{listings}%
\usepackage{multirow}
\usepackage{multicol}
\usepackage{amsmath,amssymb,amsfonts}
\usepackage{amsthm}
\usepackage{mathrsfs}
\usepackage{float}
\usepackage{bm}
\usepackage{caption}
\usepackage{hyperref}

\usepackage{tabularx}
\usepackage{array}
\usepackage{pdflscape}

\title{Depth-progressive diffusion-prior-regularized \\full-waveform inversion}

\author{
    {Shijun Cheng}\\
	Research Center for Computational and Exploration Geophysics, \\
    State Key Laboratory of Precision Geodesy, \\
	Innovation Academy for Precision Measurement Science and Technology, Chinese Academy of Sciences\\
	Wuhan 430077, China \\
    \And
    {Tariq Alkhalifah} \\
	Division of Physical Science and Engineering, \\
    King Abdullah University of Science and Technology, \\
    Thuwal 23955-6900, Saudi Arabia. \\
    [3ex]
  $^{*}$Corresponding author: \textbf{Shijun Cheng}~(\texttt{sjcheng.academic@gmail.com})
}

\renewcommand{\shorttitle}{MTIDR for DAS denoising}

\hypersetup{
pdftitle={A template for the arxiv style},
pdfsubject={q-bio.NC, q-bio.QM},
pdfauthor={David S.~Hippocampus, Elias D.~Striatum},
pdfkeywords={First keyword, Second keyword, More},
}

\begin{document}
\maketitle

\begin{abstract}
Full-waveform inversion is severely ill-posed, and its accuracy degrades with depth because deep structures are often weakly illuminated, and thus constrained by surface-recorded data, so the information naturally progresses from shallow to deep. Existing diffusion-based regularization ignores this behavior and applies the prior uniformly over the whole model. We propose a depth-progressive diffusion regularization framework that instead injects the prior in line with the shallow-to-deep progression of information: each deep patch is regenerated or corrected conditioned on the trusted shallow structure above it, protecting the data-constrained shallow section while concentrating the prior where the data are weakest. We develop two realizations of this idea: a stage-wise strategy that fully regenerates the deep model from a growing shallow anchor and an interleaved strategy that applies a single reverse step to each patch. Experiments on the Overthrust and SEG/EAGE models show that both strategies substantially outperform conventional FWI and conventional whole-model diffusion-regularized FWI, while a test on the out-of-distribution Marmousi model reveals that the incremental single-step strategy is more robust when the target departs from the training distribution. 
\end{abstract}

\keywords{Full-waveform inversion \and Diffusion models \and  Depth-progressive \and Regularization}

\section{Introduction}

Full-waveform inversion (FWI) reconstructs high-resolution subsurface velocity models by iteratively minimizing the misfit between observed and simulated seismic data \citep{tarantola1984inversion, VirieuxOperto2009}. Despite its theoretical appeal, the practical success of FWI is hampered by its strong nonlinearity and ill-posedness. Acquisition apertures that are often restricted to the Earth's surface, band-limited sources lacking low frequencies, and noise render the inverse problem severely underdetermined, and gradient-based optimization is prone to cycle skipping when the initial model is inaccurate \citep{VirieuxOperto2009}. A further, often underappreciated, manifestation of this ill-posedness is its depth dependence: for surface-recorded data, shallow structures are illuminated by both diving waves and reflections with dense angular coverage, whereas deep structures are constrained mainly by narrow-aperture reflection energy and late-arriving diving waves. As a result, FWI naturally converges in a shallow-to-deep fashion, with the shallow subsurface structure stabilizing early in the iterations while the deeper parts remain poorly resolved and dominated by artifacts for a long time.

Regularization is the classic remedy for ill-posedness. Conventional choices, such as Tikhonov and total-variation penalties \citep{asnaashari2013regularized, esser2018total}, encode generic smoothness or blockiness assumptions that only loosely reflect the geology we expect. Deep learning has opened the door to data-driven priors that capture far richer descriptions of realistic velocity structures, ranging from network reparameterizations of the model \citep{wu2019parametric, he2021reparameterized} to learned plug-and-play denoisers and generative priors. Among generative approaches, diffusion models \citep{ho2020denoising, song2021score} have recently emerged as the state of the art thanks to their stable training and their ability to represent complex, multi-modal distributions of velocity models. Diffusion models have been successfully applied in seismic processing and inversion tasks, including velocity model building (VMB) and FWI regularization. In the latter category, \citet{wang2023prior} interleave conventional FWI updates with reverse diffusion steps, treating the current model estimate as a noisy sample on the diffusion trajectory, while \citet{taufik2024learned} learn a score-based prior over elastic velocity models and inject it into the inversion through regularized updates. These diffusion-regularized FWI schemes (which we refer to as DiffFWI) consistently demonstrate improved convergence and cleaner models than conventional FWI.

However, most existing DiffFWI approaches operate on the velocity model as a global image and apply diffusion-based denoising to the entire model at each regularization step \citep{wang2023prior, taufik2024learned, li2026learned}. Consequently, the learned prior acts simultaneously on model components with markedly different levels of data support. A recent wavenumber-aware extension partially addresses this issue by progressively controlling the spatial scales introduced by the diffusion prior \citep{TaufikWavenumber2025}. However, it does not explicitly account for the spatially varying reliability of the FWI estimate along depth. This distinction is important because the penetration depth and angular coverage of diving waves are limited, while short-aperture reflections provide insufficient low-to-intermediate-wavenumber sensitivity to deep structures \citep{VirieuxOperto2009, ZhouJointFWI2015, alkhalifah2016full}. Under limited-aperture acquisition, deep model parameters generally contribute less to the FWI gradient than shallow parameters, resulting in reduced sensitivity and poorer reconstruction at depth \citep{LiuSoftDTW2023}. This mismatch between global prior injection and depth-dependent data sensitivity can be problematic. Early in the inversion, the deep part of the model attains little reliable information, as it depends on the accuracy of the shallow part. Therefore, applying a whole-model reverse-diffusion step may introduce geologically plausible but weakly data-constrained structures at depth without fully exploiting the already reliable shallow section. Later in the inversion, repeatedly applying the same global denoising operation may unnecessarily modify shallow structures that have already been well resolved. In other words, although the information content of the evolving FWI model varies strongly with depth \citep{harsuko2025propagating}, the diffusion prior is commonly imposed without an explicit depth-dependent mechanism.

In our previous work, we developed a depth-progressive generative framework for VMB, in which a conditional diffusion model learns the distribution of deep velocity patches conditioned on the overlying shallow patch, depth-location encodings, and, optionally, auxiliary information such as well logs or a background model \citep{chengdiffvmbpart1, chengdiffvmbpart2}. Given a reliable shallow section, the model autoregressively extrapolates the velocity structure downward, patch by patch, mimicking the way geological knowledge propagates with depth. This generative paradigm is naturally matched to the shallow-to-deep information flow of FWI, which motivates the present work.

In this paper, we integrate depth-progressive generation into FWI as a regularizer, so that the prior is injected in a manner consistent with where and when the data are able to constrain the model. We investigate two complementary strategies that differ in the strength of the prior they apply. In the first strategy (full reverse sampling), the inversion is divided into stages: after a fixed number of FWI iterations, the shallow part of the current model, down to a trust depth that grows across stages, is retained as a prior, and the model below it is rebuilt from scratch by a full (accelerated) reverse diffusion process conditioned on that shallow prior. The rebuilt model then initializes the next stage. This corresponds to a strong prior that fully regenerates the deep model. In the second strategy (single reverse step), we follow the spirit of conventional DiffFWI and interleave FWI iterations with individual reverse diffusion steps taken from the tail of the diffusion schedule. Crucially, each reverse step is applied in a depth-progressive fashion, sweeping the model from top to bottom with each deep patch conditioned on the freshly regularized patch above it. This corresponds to a weak prior that only nudges the model by a single step. The two strategies therefore differ in the strength of the injected prior rather than in how often it is applied, and in our experiments both are interleaved with the same number of FWI iterations. Within the second strategy, we further identify a key design choice: using the predicted clean model $\hat{\bm{x}}_0$ as the regularized update, rather than the reverse-transition mean, which we show empirically to be superior. We validate the proposed framework on the Overthrust and SEG/EAGE salt models, which are in distribution with respect to the training set of the diffusion prior, and on the Marmousi model as an out-of-distribution test. Comparisons against conventional FWI and conventional whole-model DiffFWI demonstrate that aligning the prior injection with the depth-progressive information flow of FWI accelerates convergence, sharpens deep structures, and clarifies the trade-offs between the two strategies under in- and out-of-distribution conditions.

The main contributions of this paper are as follows. 
\begin{itemize}
    \item We propose a depth-progressive diffusion regularization framework for FWI that injects the generative prior in accordance with the shallow-to-deep convergence of the inversion, in contrast to existing whole-model diffusion regularization.
    \item We develop and analyze two realizations of this framework, a stage-wise full-reverse-sampling strategy and an interleaved single-reverse-step strategy, both of which protect the data-constrained shallow section while concentrating the prior where the data are weakest.
    \item For the single-step strategy, we show that regularizing with the predicted clean model $\hat{\bm{x}}_0$ instead of the reverse-transition mean yields consistently better inversion accuracy, and we provide an interpretation of this behavior.
    \item We present a systematic in- and out-of-distribution evaluation, complemented by tests under missing low frequencies and noise, that exposes the strengths and limitations of the strong and weak prior-injection strategies.
\end{itemize}

\section{Method}

\subsection{Full-waveform inversion}

Let $\bm{m} \in \mathbb{R}^{n_z \times n_x}$ denote the discretized P-wave velocity model and $\bm{d}_{\mathrm{obs}}$ the observed data. FWI seeks the model that minimizes the data misfit
\begin{equation}
J(\bm{m}) \;=\; \tfrac{1}{2} \left\lVert
\mathcal{F}(\bm{m}) - \bm{d}_{\mathrm{obs}} \right\rVert_2^2 ,
\label{eq:fwi_objective}
\end{equation}
where $\mathcal{F}$ is the forward-modeling operator given by the acoustic wave equation. A gradient-based scheme updates the model as
\begin{equation}
\tilde{\bm{m}}_{k} \;=\; \bm{m}_{k} - \alpha_k \,
\nabla_{\bm{m}} J(\bm{m}_{k}),
\label{eq:fwi_update}
\end{equation}
with step length $\alpha_k$. Because deep regions of the model are weakly illuminated, the sensitivity of $J$ to deep perturbations is often small, and the sequence $\{\bm{m}_k\}$ typically converges from shallow to deep. Our regularization framework is designed to respect exactly this behavior: rather than penalizing the whole model uniformly, we periodically replace the update $\tilde{\bm{m}}_{k}$ by a projection onto the learned prior that trusts the shallow section and regenerates or corrects the deeper section conditioned on it,
\begin{equation}
\bm{m}_{k+1} \;=\; \mathrm{DiffVMB}\!\left[\tilde{\bm{m}}_{k}\right],
\label{eq:reg_update}
\end{equation}
where $\mathrm{DiffVMB}[\cdot]$ denotes the depth-progressive diffusion operator described below.

\subsection{Depth-progressive conditional diffusion prior}
We briefly review the depth-progressive VMB framework that serves as our prior \citep{chengdiffvmbpart1, chengdiffvmbpart2}. The velocity model is partitioned in depth into overlapping patches of height $h$ (the patch depth size), extracted with a vertical stride $s_z < h$. Let $\bm{x}_0 \in \mathbb{R}^{h \times n_x}$ denote a deep velocity patch, and let $\bm{c}$ collect the conditioning information: the overlying (shallower) velocity patch, two channels encoding the normalized depths of the top and bottom patches, and, optionally, auxiliary constraints such as sparse well logs or a smooth background model. A denoising diffusion probabilistic model \citep{ho2020denoising} defines a forward process that gradually corrupts $\bm{x}_0$ into a noisy patch $\bm{x}_t$ with Gaussian noise,
\begin{equation}
q(\bm{x}_t \mid \bm{x}_0) \;=\;
\mathcal{N}\!\left(\bm{x}_t;\, \sqrt{\bar{\alpha}_t}\,\bm{x}_0,\,
(1-\bar{\alpha}_t)\,\mathbf{I}\right),
\qquad t = 1,\dots,T,
\label{eq:forward}
\end{equation}
where $\bar{\alpha}_t = \prod_{s=1}^{t} \alpha_s$ follows a prescribed noise schedule. Using the reparameterization trick, a noisy sample $\bm{x}_t$ at time step $t$ can be drawn in closed form as
\begin{equation}
\bm{x}_t \;=\;
\sqrt{\bar{\alpha}_t}\,\bm{x}_0 + \sqrt{1-\bar{\alpha}_t}\,\bm{\epsilon},
\qquad
\bm{\epsilon} \sim \mathcal{N}(\bm{0}, \mathbf{I}).
\label{eq:reparam}
\end{equation}
Rather than predicting the injected noise, we train a U-Net $\bm{x}_\theta(\bm{x}_t, \bm{c}, t)$ to directly predict the clean deep patch from its noisy version by minimizing
\begin{equation}
\mathcal{L}(\theta) \;=\;
\mathbb{E}_{\bm{x}_0, \bm{c}, t, \bm{\epsilon}}
\left\lVert \bm{x}_0 -
\bm{x}_\theta\!\left(\bm{x}_t,\, \bm{c},\, t\right)
\right\rVert_2^2 ,
\label{eq:training}
\end{equation}
where $\bm{x}_t$ is given by equation~\ref{eq:reparam}. At inference time, given a trusted shallow patch, the model generates the patch immediately below it by a reverse diffusion process. The generated patch then becomes the condition for the next deeper patch, and the procedure is repeated autoregressively until the bottom of the model is reached. Overlapping predictions are blended with a one-dimensional Gaussian weighting in depth (standard deviation $\sigma_z = h/8$ in our implementation) to suppress patch seams. Because the reverse process is stochastic, we can draw an ensemble of $B$ realizations in parallel. The ensemble mean serves as the point estimate, and the ensemble standard deviation provides a proxy for generative uncertainty.

Two ingredients of the reverse process are needed below. First, since the U-Net $\bm{x}_\theta$ is trained to output the clean patch directly (equation~\ref{eq:training}), its prediction at any time step is our estimate of $\bm{x}_0$, which we denote $\hat{\bm{x}}_0 \equiv \bm{x}_\theta(\bm{x}_t, \bm{c}, t)$. Second, the single-step reverse transition is Gaussian,
\begin{equation}
p_\theta(\bm{x}_{t-1} \mid \bm{x}_t, \bm{c}) \;=\;
\mathcal{N}\!\left(\bm{x}_{t-1};\,
\bm{\mu}_\theta(\bm{x}_t, \bm{c}, t),\,
\sigma_t^2 \mathbf{I}\right),
\label{eq:posterior}
\end{equation}
whose mean $\bm{\mu}_\theta$ is a convex combination of $\bm{x}_t$ and $\hat{\bm{x}}_0$ determined by the noise schedule. These two quantities, the direct clean-patch estimate $\hat{\bm{x}}_0$ and the reverse-transition mean $\bm{\mu}_\theta$, define the two variants of the single-step regularization that we contrast in Strategy~2. For accelerated full generation, used in Strategy~1, we use denoising diffusion implicit models (DDIM) \citep{SongDDIM2021}, which deterministically map $\bm{x}_T$ to $\bm{x}_0$ through a small number of reverse steps.

\begin{figure}
\centering
\includegraphics[width=1\textwidth]{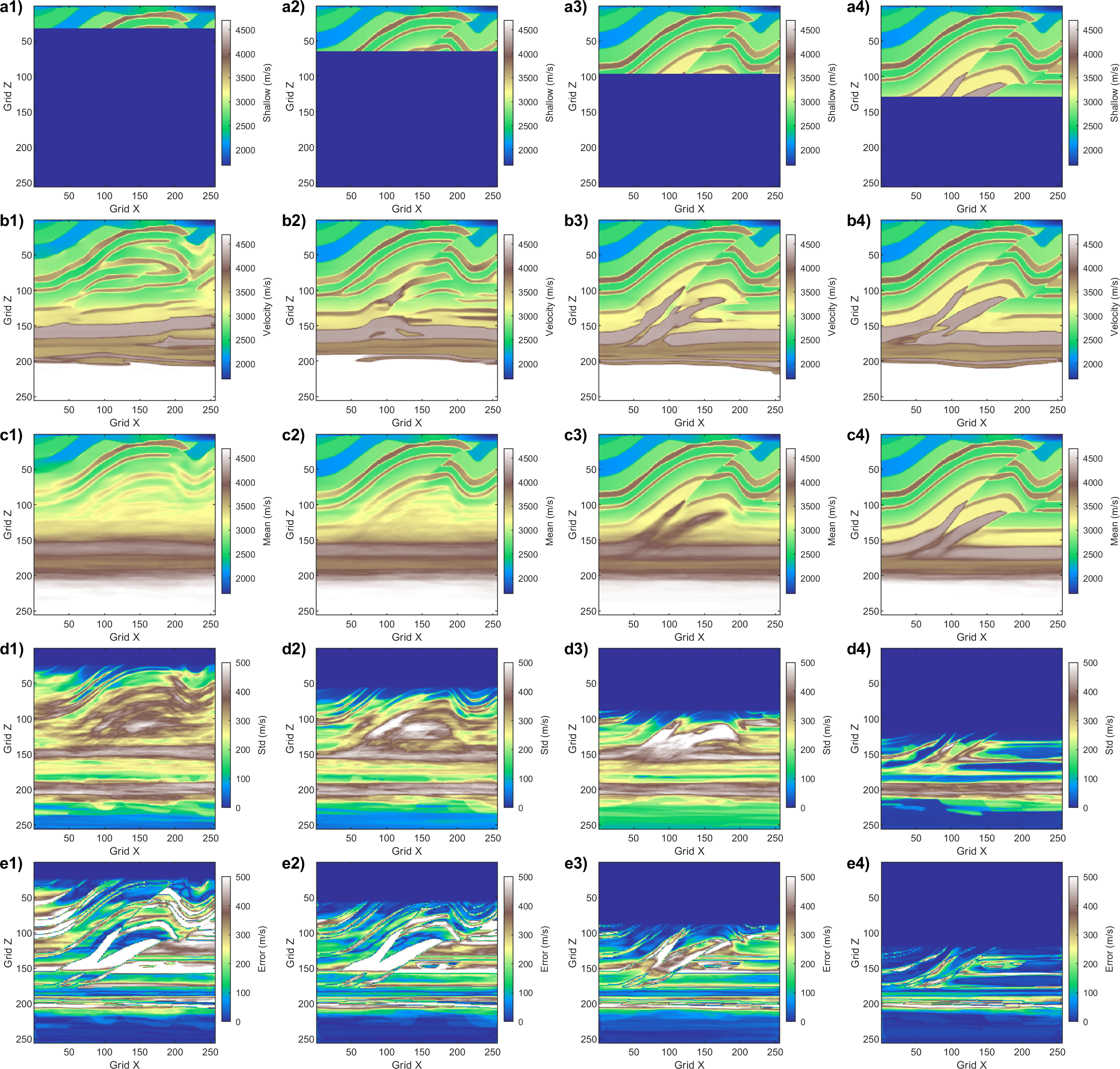}
\caption{Effect of the shallow-prior thickness on depth-progressive velocity model building. From left to right, the shallow prior is taken from the true model (Figure~\ref{fig1}a) down to $32$, $64$, $96$, and $128$ grid points. (a1--a4) The shallow priors used as conditions. (b1--b4) A single stochastic
realization generated from each shallow prior. (c1--c4) The mean of $50$
realizations. (d1--d4) The corresponding standard deviation. (e1--e4) The
absolute error between the mean and the true model. }
\label{fig_explain}
\end{figure}

\begin{algorithm}
\caption{Strategy 1: stage-wise full reverse sampling}
\begin{algorithmic}[1]
\Require initial model $\bm{m}^{(0)}$, observed data $\bm{d}_{\mathrm{obs}}$, trained diffusion model $\bm{x}_\theta$, the patch depth size $h$, number of stages $N_{\mathrm{stage}}$, FWI iterations per stage $K_1$, DDIM steps $N_s$, ensemble size $B$; optionally well logs $\bm{w}$ and background model $\bm{b}$
\State Initialize trust depth $D_0 = h$ and increment $\Delta D = \lfloor (n_z - h)/N_{\mathrm{stage}} \rfloor$
\For{$j = 0, \dots, N_{\mathrm{stage}}-1$}
  \State Run $K_1$ FWI iterations to update the model: $\tilde{\bm{m}} \gets \mathrm{FWI}(\bm{m}^{(j)}, K_1)$
  \State Retain the section above $D_j$ as the shallow prior: $\bm{p}_0 \gets \tilde{\bm{m}}[D_j-h:D_j]$
  \For{each window $\bm{p}_l$ below $D_j$ (top to bottom, stride $s_z$)}
    \State Generate $B$ realizations by $N_s$-step DDIM, conditioned on the patch above:
    \Statex \hspace{5em} $\bm{p}_l^{(b)} = \mathrm{DDIM}_{N_s}(\bm{z}^{(b)};\, \bm{c}_l),\ \ \bm{c}_l = \{\bm{p}_{l-1}, \bm{e}(z_l), \bm{w}_l, \bm{b}_l\},\ \ b=1,\dots,B$
    \State Take the ensemble mean as the regenerated patch: $\bar{\bm{p}}_l = \tfrac{1}{B}\sum_b \bm{p}_l^{(b)}$
  \EndFor
  \State Blend overlapping windows (Gaussian depth weights) and smooth:
  \Statex \hspace{5em} $\bm{m}^{(j+1)} = G_{3\times3}[\,\mathrm{blend}(\tilde{\bm{m}}[:D_j], \{\bar{\bm{p}}_l\})\,]$
  \State Update trust depth: $D_{j+1} = \min(D_j + \Delta D,\ n_z - h)$
\EndFor
\end{algorithmic}
\label{alg:strategy1}
\end{algorithm}

\begin{figure*}[t]
\centering
\includegraphics[width=1\textwidth]{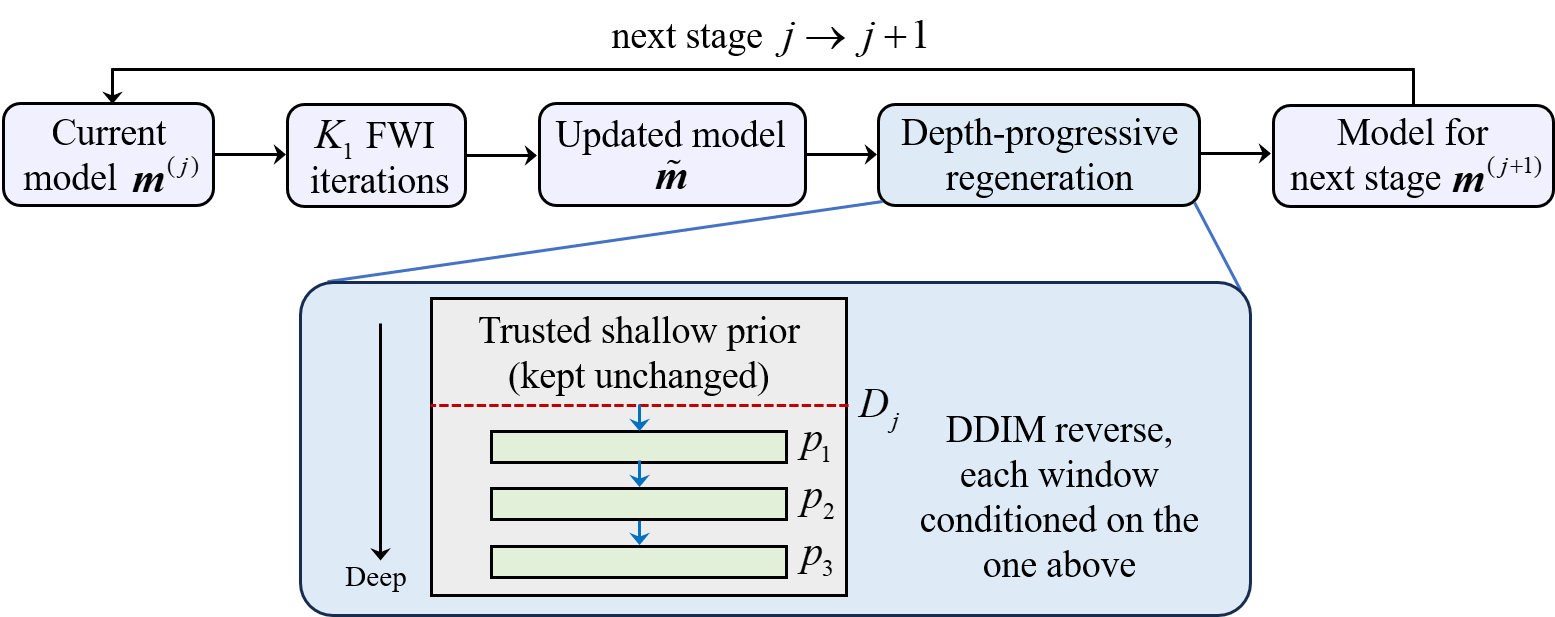}
\caption{Workflow of the depth-progressive diffusion regularization for FWI, illustrated for Strategy~1. At each stage, $K_1$ conventional FWI iterations update the current model $\bm{m}^{(j)}$ to $\tilde{\bm{m}}$; the section above the trust depth $D_j$ is retained as the shallow prior, while the section below is regenerated from top to bottom by a full DDIM reverse process, each window conditioned on the freshly generated window above it (autoregressive in depth). The regenerated model initializes the next stage, and $D_j$ deepens as the inversion proceeds.}
\label{fig:workflow1}
\end{figure*}

\subsection{Strategy 1: Stage-wise full reverse sampling}

The design of this strategy is motivated by a simple but consistent observation about the depth-progressive prior: the more reliable the shallow condition at depth, the more accurate and more certain the generated deep model. Figure~\ref{fig_explain} illustrates this behavior. Using the trained diffusion model of the previous section, we condition the generation on shallow priors of increasing thickness, taken from the true model (Figure~\ref{fig1}a) down to $32$, $64$, $96$, and $128$ grid points (Figures~\ref{fig_explain}a1--a4). For each case, we show a single stochastic realization (Figures~\ref{fig_explain}b1--b4), the mean of $50$ realizations (Figures~\ref{fig_explain}c1--c4), the corresponding standard deviation (Figures~\ref{fig_explain}d1--d4), and the error of the mean with respect to the true model (Figures~\ref{fig_explain}e1--e4). As the shallow prior extends deeper, both the reconstruction error and the generative uncertainty decrease markedly, and the deep structures become progressively sharper and better positioned. This is intuitive: a thicker reliable shallow section leaves less of the model to be inferred and provides a stronger structural anchor for the autoregressive downward extrapolation.

This observation maps naturally onto the shallow-to-deep convergence of FWI. As the inversion proceeds, the shallow section is recovered first and with increasing fidelity, so it can serve as a trustworthy condition from which the poorly constrained deep section is regenerated. Moreover, because the depth to which the data reliably constrain the model grows with the iterations, we can afford to trust, and therefore condition on, a progressively thicker shallow section as the inversion advances. This is precisely the mechanism we build into Strategy~1. Thus, this strategy relies heavily on having an accurate shallow estimate before moving deeper. 

Concretely, the first strategy divides the inversion into $N_{\mathrm{stage}}$ stages and applies the prior as a strong correction. The overall workflow is illustrated in Figure~\ref{fig:workflow1} and summarized in Algorithm~\ref{alg:strategy1}. Each stage $j$ proceeds in three steps. 

\emph{(i) Data-driven update.} Starting from the current model, we perform $K_1$ conventional FWI iterations (equation~\ref{eq:fwi_update}), yielding $\tilde{\bm{m}}$.

\emph{(ii) Depth-progressive regeneration.} We define a trust depth $D_j$ that grows across stages, reflecting the growing reliability of the shallow inversion result. In our implementation, the trust depth increases by a fixed increment $\Delta D$ per stage,
\begin{equation}
D_j \;=\; h + j\,\Delta D,
\qquad
\Delta D \;=\; \left\lfloor \frac{n_z - h}{N_{\mathrm{stage}}} \right\rfloor,
\qquad
j = 0, 1, \dots, N_{\mathrm{stage}}-1,
\label{eq:trust_schedule}
\end{equation}
so that the trusted shallow section deepens uniformly from the top patch to the full model over the course of the inversion, and $D_j$ is capped at $n_z - h$. This fixed schedule is what we adopt in the numerical examples for simplicity. In practice, however, the trust depth need not follow a preset rule. Since the reliability of the shallow model is directly reflected in the flatness of the angle-domain common-image gathers, one can instead pick $D_j$ adaptively as the depth down to which the gathers are flattened, and take that data-constrained zone as the shallow prior. The section of $\tilde{\bm{m}}$ above $D_j$ is kept unchanged as the shallow prior. Below $D_j$, the model is regenerated from scratch. Sweeping a window of height $h$ downward with stride $s_z$, we denote by $\bm{p}_l$ the $l$-th window, whose top index is $z_l = D_j - h + l\,s_z$. Each window is generated by a full DDIM reverse process (with $N_s$ sampling steps) conditioned on the patch immediately above it,
\begin{equation}
\bm{p}_l^{(b)} \;=\; \mathrm{DDIM}_{N_s}\!\left(\bm{z}^{(b)};\, \bm{c}_l\right),
\qquad
\bm{c}_l \;=\; \left\{\bm{p}_{l-1},\, \bm{e}(z_l),\, \bm{w}_l,\, \bm{b}_l\right\},
\qquad
b = 1, \dots, B,
\label{eq:strategy1_window}
\end{equation}
where $\bm{z}^{(b)} \sim \mathcal{N}(\bm{0}, \mathbf{I})$ is a random seed and $\bm{c}_l$ collects the conditioning information for the window: the freshly generated patch $\bm{p}_{l-1}$ from the previous window (with $\bm{p}_0$ set to the trusted patch just above $D_j$), the depth encoding $\bm{e}(z_l)$, and, when available, the co-located well-log constraint $\bm{w}_l$ and background-model patch $\bm{b}_l$. Using $\bm{p}_{l-1}$ rather than the FWI estimate makes the generation autoregressive in depth. Because a full reverse process is a strong prior, individual realizations can differ substantially from one another, especially when the trusted shallow section is still thin and the deep model is largely inferred. As a result, a single sample may depart appreciably from the true model, as the single realizations in Figure~\ref{fig_explain} show. We therefore draw $B$ realizations in parallel and reduce them to an ensemble mean and standard deviation,
\begin{equation}
\bar{\bm{p}}_l \;=\; \frac{1}{B}\sum_{b=1}^{B} \bm{p}_l^{(b)},
\qquad
\bm{\varsigma}_l \;=\; \mathrm{std}_{b}\!\left(\bm{p}_l^{(b)}\right).
\label{eq:strategy1_ensemble}
\end{equation}
The ensemble mean $\bar{\bm{p}}_l$ is taken as the regenerated patch. Averaging suppresses the case-to-case variability and yields an estimate that is both closer to the true model and smoother than any single sample (cf. the mean versus the single realizations in Figure~\ref{fig_explain}), which in turn provides a cleaner initial model for the next stage of inversion. The ensemble standard deviation $\bm{\varsigma}_l$ is retained as a proxy for generative uncertainty.

\emph{(iii) Re-initialization.} The regenerated windows are blended with the one-dimensional Gaussian depth weighting to suppress patch seams, and a light Gaussian smoothing (a $3\times3$ kernel) is then applied to suppress residual seams and high-frequency generative artifacts that could otherwise contaminate the FWI gradient. The result, which we write compactly as the depth-progressive diffusion operator $\mathrm{DiffVMB}(\cdot)$ acting on the current estimate, initializes stage $j{+}1$:
\begin{equation}
\bm{m}^{(j+1)} \;=\;
G_{3\times3} \!\left[
\mathrm{DiffVMB}\!\left(\tilde{\bm{m}}^{(j)};\, D_j,\, N_s\right)
\right].
\label{eq:strategy1}
\end{equation}

In this strategy, the prior fully re-synthesizes the deep model at every stage. Early on, when the deep section of the FWI estimate is essentially uninformative, this replaces deep artifacts with geologically plausible structure extrapolated from the trustworthy shallow section, which in turn improves the kinematic accuracy of the wavefields illuminating the deep model in the next stage. As stages progress and $D_j$ deepens, an increasingly large portion of the model is protected from the prior and governed purely by the data.

\begin{algorithm}
\caption{Strategy 2: interleaved single reverse steps}
\begin{algorithmic}[1]
\Require initial model $\bm{m}$, observed data $\bm{d}_{\mathrm{obs}}$, trained diffusion model $\bm{x}_\theta$, the patch depth size $h$, tail length $T_0$, FWI iterations per step $K_2$; optionally well logs $\bm{w}$ and background model $\bm{b}$
\For{$t = T_0, \dots, 1$}
  \State Run $K_2$ FWI iterations to update the model: $\tilde{\bm{m}} \gets \mathrm{FWI}(\bm{m}, K_2)$
  \State Take the top $h$ grid points as the shallow condition: $\bm{\mu}_0 \gets \tilde{\bm{m}}[0:h]$
  \For{each window below (top to bottom, stride $s_z$)}
    \State Treat the FWI patch as the noisy sample and predict the clean patch:
    \Statex \hspace{5em} $\bm{x}_t = \tilde{\bm{m}}[z_l:z_l+h],\quad \hat{\bm{x}}_0 = \bm{x}_\theta(\bm{x}_t, \bm{c}_l, t),\quad \bm{c}_l = \{\bm{\mu}_{l-1}, \bm{e}(z_l), \bm{w}_l, \bm{b}_l\}$
    \State Form the reverse-transition mean $\bm{\mu}_l$ (equation~\ref{eq:ddim_mean}) as the condition for the next window
    \State Accumulate $\hat{\bm{x}}_0$ into the regularized model
  \EndFor
  \State Blend overlapping windows and smooth: $\bm{m} \gets G_{3\times3}[\,\mathrm{blend}(\cdot)\,]$
\EndFor
\end{algorithmic}
\label{alg:strategy2}
\end{algorithm}

\begin{figure*}
\centering
\includegraphics[width=1\textwidth]{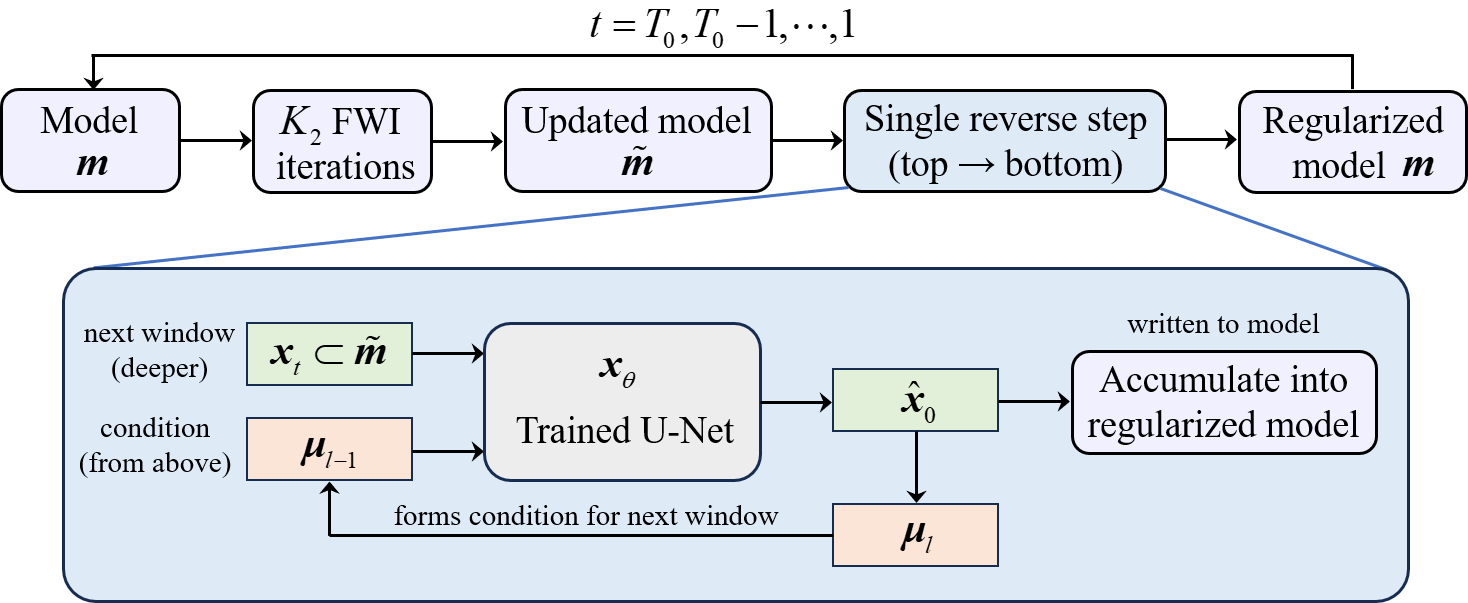}
\caption{Depth-progressive single reverse step used in Strategy~2. After $K_2$ FWI iterations, the model is regularized from top to bottom by a single reverse step at diffusion time $t$. For each window, the FWI patch $\bm{x}_t \subset \tilde{\bm{m}}$ and the condition $\bm{\mu}_{l-1}$ from the window above are passed to the network $\bm{x}_\theta$, which predicts the clean patch $\hat{\bm{x}}_0$. The predicted $\hat{\bm{x}}_0$ is accumulated into the regularized model, while the reverse-transition mean $\bm{\mu}_l$ formed from it serves as the condition for the next, deeper window. The procedure repeats over the last $T_0$ diffusion time steps.}
\label{fig:workflow2}
\end{figure*}

\subsection{Strategy 2: Interleaved single reverse steps}

The second strategy injects the prior weakly but frequently, in the spirit of conventional DiffFWI \citep{wang2023prior}, yet again in a depth-progressive fashion. We reserve the last $T_0$ time steps of the diffusion schedule (the low-noise tail) and associate each of them with a block of FWI iterations. For $t = T_0, T_0-1, \dots, 1$, we first perform $K_2$ FWI iterations to obtain $\tilde{\bm{m}}$ and then apply a single reverse diffusion step at time $t$ to regularize it, sweeping the model from shallow to deep. The overall procedure is illustrated in Figure~\ref{fig:workflow2} and summarized in Algorithm~\ref{alg:strategy2}.

Unlike Strategy~1, the trusted shallow prior here does not evolve across the schedule. At every reverse step, we simply take the top $h$ grid points of $\tilde{\bm{m}}$, i.e., one patch depth, as the initial shallow condition, because the goal now is to inject the prior into every deep patch rather than to regenerate the deep model from a thick anchor. Starting from this shallow condition, a window of height $h$ sweeps downward with stride $s_z$. Denoting by $\bm{p}_l$ the $l$-th window and by $z_l = l\,s_z$ its top index, the corresponding patch of $\tilde{\bm{m}}$ is treated directly as the noisy sample $\bm{x}_t$ at time $t$, without re-injecting synthetic noise, and the network predicts the clean patch conditioned on the structure above,
\begin{equation}
\bm{x}_t \;=\; \tilde{\bm{m}}\big[z_l : z_l + h\big],
\qquad
\hat{\bm{x}}_0 \;=\; \bm{x}_\theta(\bm{x}_t,\, \bm{c}_l,\, t),
\qquad
\bm{c}_l \;=\; \left\{\bm{\mu}_{l-1},\, \bm{e}(z_l),\, \bm{w}_l,\, \bm{b}_l\right\},
\label{eq:strategy2_window}
\end{equation}
where $\hat{\bm{x}}_0$ is the network's current estimate of the true velocity at that depth, and $\bm{c}_l$ collects the conditioning information for the window: the reverse-transition mean $\bm{\mu}_{l-1}$ of the window above (with $\bm{\mu}_0$ set to the top-$h$ shallow condition), the depth encoding $\bm{e}(z_l)$, and, when available, the co-located well-log constraint $\bm{w}_l$ and background-model patch $\bm{b}_l$. From this prediction, the mean of the reverse transition is formed in the DDIM sense,
\begin{equation}
\bm{\mu}_l \;=\;
\sqrt{\bar{\alpha}_{t-1}}\,\hat{\bm{x}}_0
\;+\;
\sqrt{1-\bar{\alpha}_{t-1}}\;
\frac{\bm{x}_t - \sqrt{\bar{\alpha}_t}\,\hat{\bm{x}}_0}
{\sqrt{1-\bar{\alpha}_t}},
\label{eq:ddim_mean}
\end{equation}
and $\bm{x}_{t-1}$ is then obtained through equation~\ref{eq:posterior}. The reverse-transition mean $\bm{\mu}_l$ of the current window serves as the condition for the window immediately below it, whose own $\bm{x}_t$ is again taken from $\tilde{\bm{m}}$; in this way the correction propagates coherently downward, patch by patch, until the bottom of the model is reached. In contrast to Strategy~1, we do not draw an ensemble here but generate a single realization per reverse step. Because the prior is injected in a weak, single-step form starting from the FWI patch rather than from noise, the stochastic variability between realizations is small, so ensemble averaging is unnecessary. Meanwhile, using a single sample makes the regularization markedly cheaper. Overlapping windows are then blended with Gaussian depth weights, and a $3\times3$ Gaussian smoothing finalizes the update before the next block of FWI iterations.

Treating the FWI estimate itself as $\bm{x}_t$ deserves a comment. In this low-noise regime, the residual errors of the FWI update (deep-model artifacts, gradient leakage, and acquisition-footprint-like perturbations) play the role of the corruption that the denoiser was trained to remove. The single reverse step thus acts as a learned, geology-aware projection that nudges the model toward the prior manifold, while the frequent FWI blocks keep it anchored to the data.

While the downward propagation of the condition always relies on the reverse-transition mean $\bm{\mu}_l$, we still have a choice for the quantity that is actually written into the regularized model at each depth, and this choice turns out to matter. The natural, schedule-consistent option is to accumulate the partially denoised mean $\bm{\mu}_l$, which moves the model only from noise level $t$ to $t-1$. A more aggressive option is to accumulate the predicted clean patch $\hat{\bm{x}}_0$ itself. The two coincide as $t \to 0$, but they differ for the moderate $t$ values at the beginning of the tail schedule. The partially denoised update removes only the fraction of the estimated error prescribed by the noise schedule. Yet the FWI model was never actually noised according to that schedule, so this fraction is essentially arbitrary, and the update retains a correspondingly arbitrary share of the model artifacts. Accumulating $\hat{\bm{x}}_0$ directly, in contrast, applies the full denoising strength of the network at every reverse step, producing a cleaner projection onto the prior at each regularization event, while the interleaved FWI iterations continually restore the data-driven detail. We compare these two options in detail in the discussion section. In our experiments, the $\hat{\bm{x}}_0$ update yields better results, and we therefore adopt it as the default in Strategy~2.

\section{Numerical Examples}

We evaluate the proposed framework, which we refer to as depth-progressive diffusion-regularized FWI (DPDiffFWI), on three benchmark velocity models: the Overthrust model, the SEG/EAGE salt model, and the Marmousi model. The first two are in distribution with respect to the training set of the diffusion prior, whereas the Marmousi model is out of distribution. This selection lets us examine not only the accuracy of the two strategies on familiar structures but also how they behave when the inversion target departs from what the prior has seen. Throughout, we benchmark both strategies against conventional FWI and against conventional whole-model DiffFWI \citep{wang2023prior}.

Before turning to the inversions, we describe how the diffusion prior is trained. We use the openly released dataset of \citet{chengdiffvmbpart1, chengdiffvmbpart2} together with the same network architecture as in their work. One addition is specific to the FWI setting: since every inversion starts from an initial model, we feed that initial model to the network as an auxiliary condition during training, and randomly drop it with a probability of $5\%$ so that the network does not become dependent on its presence. Training runs for $400{,}000$ iterations with a fixed learning rate of $1\times10^{-4}$, an exponential moving average rate of $0.999$, a batch size of $48$, and a patch depth of $h=32$ grid points, and takes about $64$ hours on a single NVIDIA A100 GPU.

The same acquisition setup is used for all three experimental models. Each velocity model is defined on a $256 \times 256$ grid with a spacing of $20$~m in both directions, and synthetic records are generated with a $10$~Hz Ricker wavelet. We place $26$ shots along the surface, starting from the left edge with a $200$~m interval, and record every shot with a fixed spread of $256$ receivers spanning the entire surface. Each record comprises $n_t = 3000$ time samples at an interval of $dt = 0.002$~s. All inversions minimize the data misfit with the Adam optimizer at a learning rate of $20$.

All four methods share the same total iteration budget of $500$ so that any difference in accuracy reflects the regularization rather than the amount of data fitting. Conventional FWI simply runs for $500$ iterations. The first strategy of DPDiffFWI splits them into $N_{\mathrm{stage}} = 10$ stages of $50$ iterations each. After every stage, the deep model is fully regenerated by drawing and averaging $B = 50$ realizations. The second strategy instead reserves the last ten diffusion time steps ($T_0 = 10$) and performs $50$ FWI iterations after each single reverse step, again reaching $500$ iterations in total. Conventional DiffFWI is configured identically to this second strategy, starting from the same time step and using the same per-step iteration count, so that the only difference between the two lies in how the prior is injected.

\begin{figure}[htbp] 
\centering
\includegraphics[width=1\textwidth]{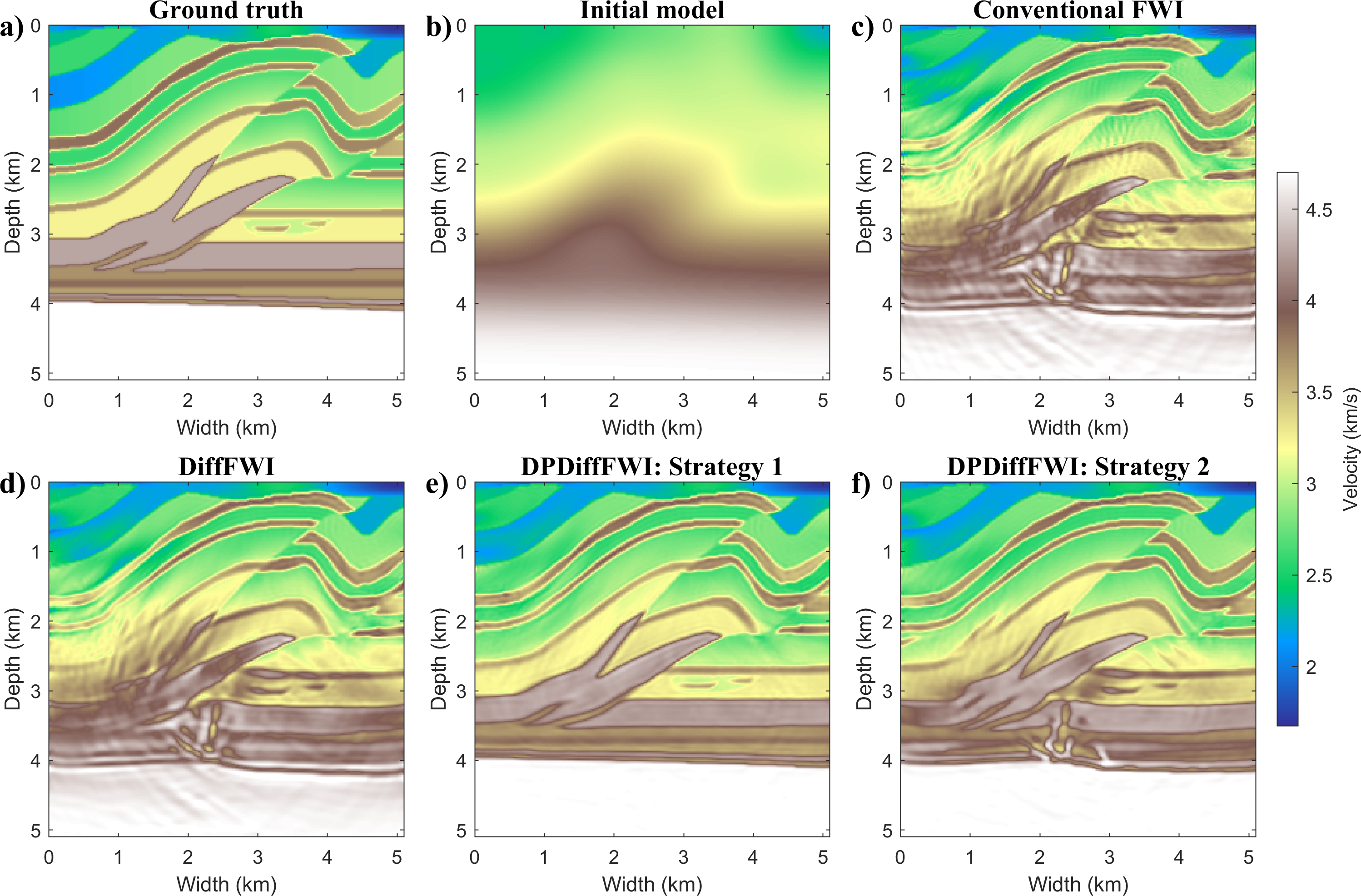}
\caption{Inversion results for the Overthrust example. (a) The true model. (b) The initial model. (c) Conventional FWI. (d) Conventional DiffFWI. (e) DPDiffFWI with Strategy 1. (f) DPDiffFWI with Strategy 2. }
\label{fig1}
\end{figure}

\subsection{In-distribution test: Overthrust model}

We first consider the Overthrust model, which lies within the training distribution of the diffusion prior. The true model is shown in Figure~\ref{fig1}a. Following common practice, the inversion is initialized from a strongly smoothed version of the true model (Figure~\ref{fig1}b), which retains only the long-wavelength trend and leaves all layer boundaries and the thrust structure to be recovered by the inversion.

Figure~\ref{fig1} compares the models recovered by the four methods. Conventional FWI (Figure~\ref{fig1}c) reconstructs the shallow section reasonably well but degrades rapidly with depth: below about $2$~km the layers are blurred, the thrust body is poorly delineated, and strong footprint-like artifacts contaminate the deep model. Conventional DiffFWI (Figure~\ref{fig1}d) sharpens some of the shallow reflectors but offers little improvement at depth, where the same deep artifacts persist. The two proposed strategies behave markedly better. Strategy~1 (Figure~\ref{fig1}e) produces the cleanest and most coherent result, with well-resolved layering throughout the section and a thrust body whose geometry closely matches the true model, and with the deep artifacts almost entirely removed. Strategy~2 (Figure~\ref{fig1}f) also improves substantially on the two baselines, recovering sharper deep structure than conventional FWI or DiffFWI, though its deep section is somewhat noisier than that of Strategy~1.

\begin{figure}[htbp] 
\centering
\includegraphics[width=1\textwidth]{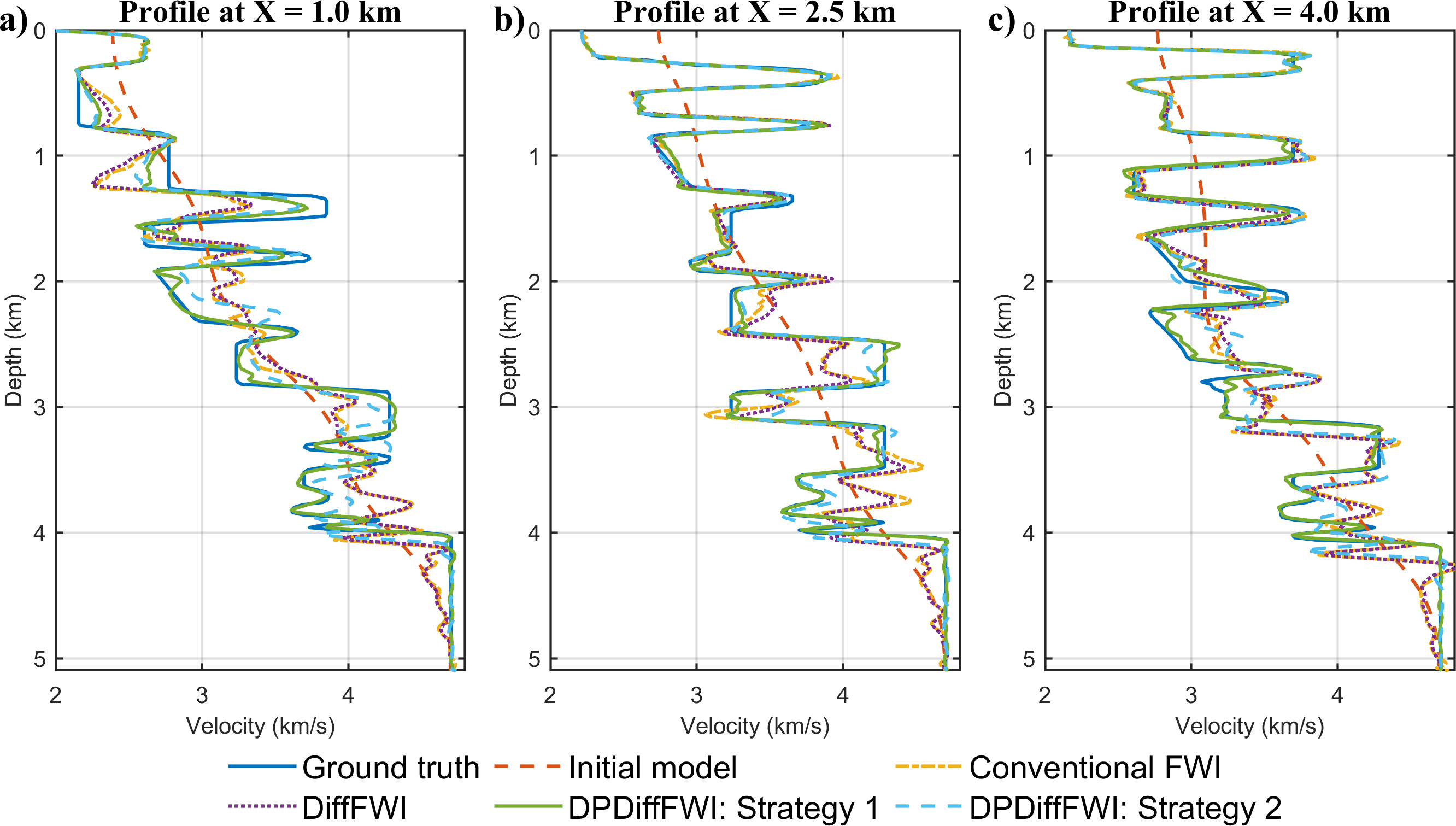}
\caption{Vertical velocity profiles extracted from the Overthrust inversion results at (a) $X = 1.0$~km, (b) $X = 2.5$~km, and (c) $X = 4.0$~km. Each panel compares the ground truth, the initial model, conventional FWI, conventional DiffFWI, DPDiffFWI with Strategy 1, and DPDiffFWI with Strategy 2.}
\label{fig2}
\end{figure}

The vertical profiles in Figure~\ref{fig2}, extracted at $X = 1.0$, $2.5$, and $4.0$~km, confirm these observations quantitatively. In the shallow part, all methods track the true velocity closely. With increasing depth, the conventional FWI and DiffFWI profiles deviate progressively from the ground truth, whereas the profiles of both proposed strategies remain close to it. In particular, Strategy~1 follows the true velocity almost everywhere, including across the sharp contrasts associated with the thrust.

\begin{table}[t]
\centering
\caption{MAE and SSIM of the final inverted models for the Overthrust example. The best value in each column is in bold.}
\label{tab:overthrust}
\begin{tabular}{lcc}
\hline
Method & MAE (m/s) & SSIM \\
\hline
Conventional FWI & 196.32 & 0.666 \\
DiffFWI & 191.43 & 0.696 \\
DPDiffFWI: Strategy 1 & \textbf{50.20} & \textbf{0.954} \\
DPDiffFWI: Strategy 2 & 127.10 & 0.751 \\
\hline
\end{tabular}
\end{table}

Table~\ref{tab:overthrust} reports the mean absolute error (MAE) and structural similarity (SSIM) of the final inverted models. The two baselines perform similarly, with MAE close to $190$~m/s and SSIM below $0.70$. Both proposed strategies improve on them by a wide margin. Strategy~1 reduces the MAE to $50.2$~m/s and raises the SSIM to $0.954$, a nearly fourfold reduction in error relative to conventional FWI, while Strategy~2 reaches an MAE of $127.1$~m/s and an SSIM of $0.751$. Consistent with the model and profile comparisons, Strategy~1 is the more accurate of the two on this in-distribution target.

\begin{figure}[htbp] 
\centering
\includegraphics[width=1\textwidth]{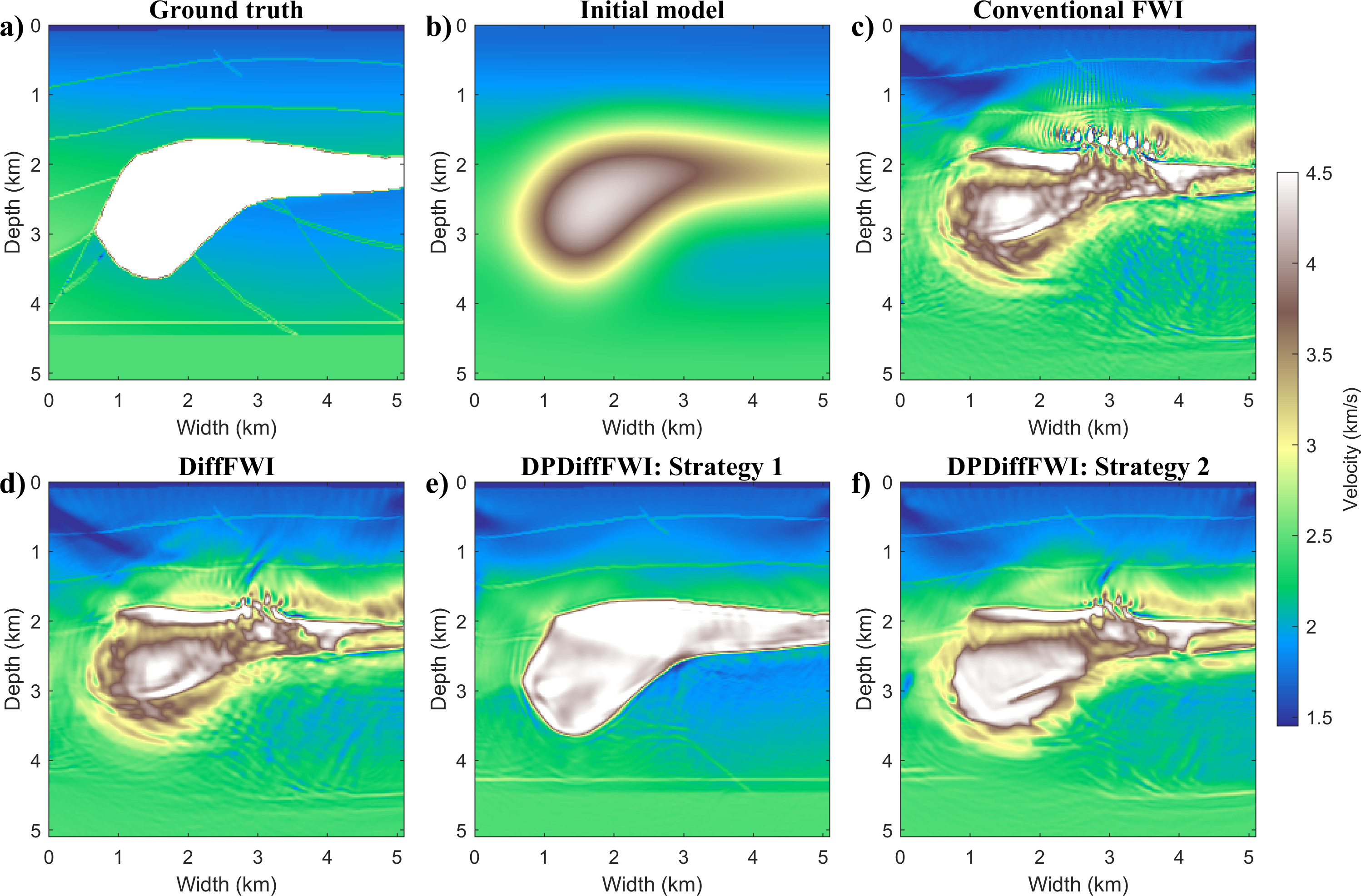}
\caption{Inversion results for the SEG/EAGE salt example. (a) The true model. (b) The initial model. (c) Conventional FWI. (d) Conventional DiffFWI. (e) DPDiffFWI with Strategy 1. (f) DPDiffFWI with Strategy 2. }
\label{fig3}
\end{figure}

\subsection{In-distribution test: SEG/EAGE salt model}

The SEG/EAGE salt model poses a harder test than the Overthrust example, because its high-velocity salt body forms a sharp, high-contrast anomaly that is notoriously difficult for gradient-based inversion to place correctly. This difficulty is compounded by the initial model (Figure~\ref{fig3}b), whose smooth salt approximation is both mispositioned and misshapen relative to the true body (Figure~\ref{fig3}a), so the inversion must reshape the salt rather than merely refine it.

The four inversions are shown in Figure~\ref{fig3}. Conventional FWI (Figure~\ref{fig3}c) fails to converge on the salt. Its shallow section is corrupted by high-wavenumber cycle-skipping artifacts, and the salt body is broken into disconnected high-velocity patches surrounded by strong noise. This failure stems mainly from the initial model: smoothing the true model distorts the velocity above the salt, which causes severe cycle skipping in that region. Conventional DiffFWI (Figure~\ref{fig3}d) suppresses part of this noise and yields a more continuous background, but the salt geometry remains poorly recovered. Strategy~1 (Figure~\ref{fig3}e) stands out clearly. The salt body is reconstructed as a single coherent block with a sharp, correctly located top and a flank geometry that closely follows the true model, and the surrounding sediments are almost free of artifacts. This improvement comes from the strong prior, which suits this in-distribution target. Strategy~2 (Figure~\ref{fig3}f) recovers a cleaner salt outline than either baseline, but its salt base and the deep flank are less well defined than in Strategy~1, and some residual noise remains beneath the body.

\begin{figure}[htbp] 
\centering
\includegraphics[width=1\textwidth]{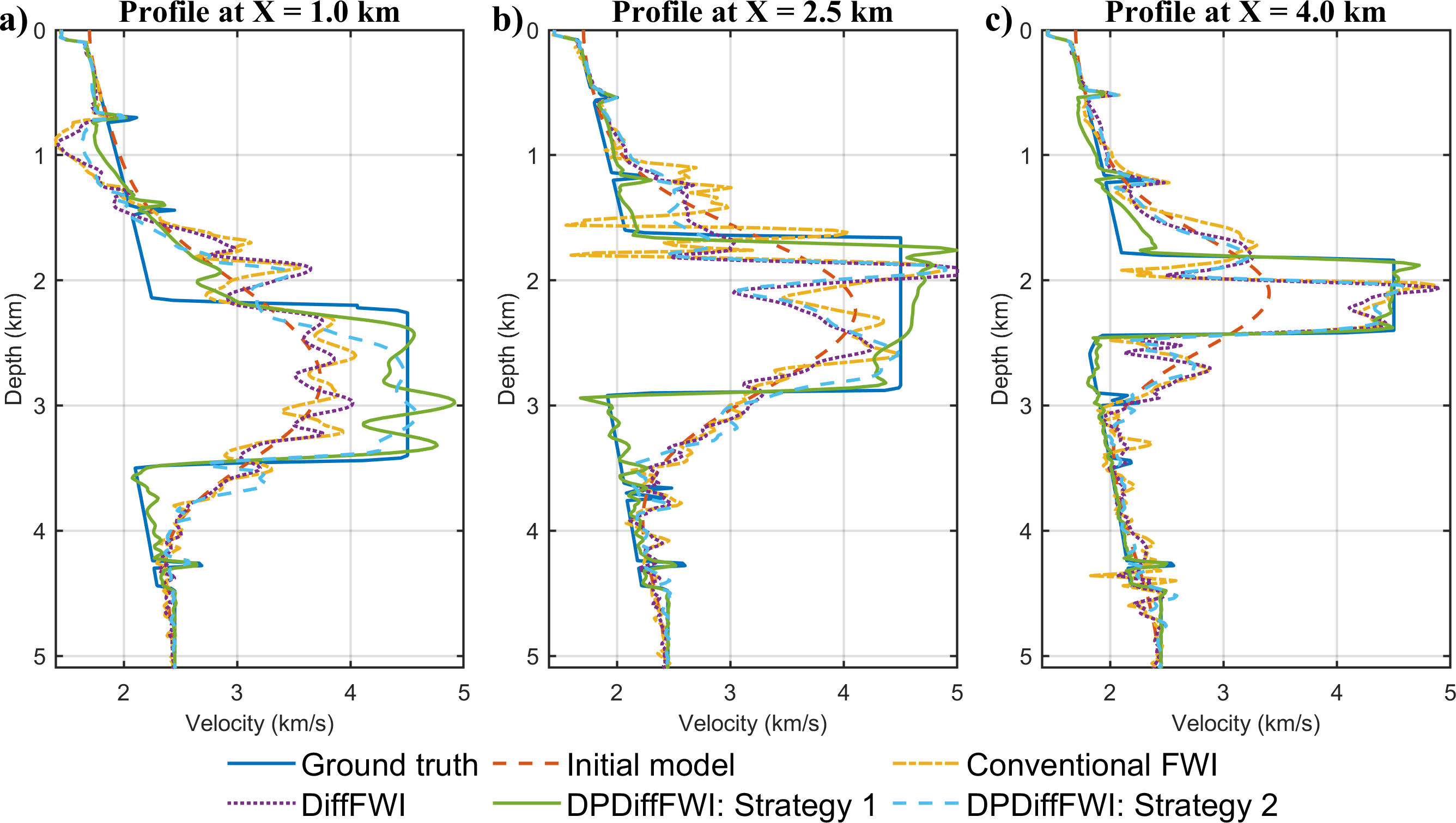}
\caption{Vertical velocity profiles extracted from the SEG/EAGE salt inversion results at (a) $X = 1.0$~km, (b) $X = 2.5$~km, and (c) $X = 4.0$~km. Each panel compares the ground truth, the initial model, conventional FWI, conventional DiffFWI, DPDiffFWI with Strategy 1, and DPDiffFWI with Strategy 2.}
\label{fig4}
\end{figure}

The profiles in Figure~\ref{fig4} sharpen this picture around the salt. The abrupt velocity jumps at the top and bottom of the salt are captured most faithfully by Strategy~1, whose curve reproduces both the location and the amplitude of the contrasts. Strategy~2 tracks the top of the salt well but rounds off the base, while the two baselines oscillate around the true interfaces, a signature of the cycle skipping visible in the model sections.

\begin{table}[t]
\centering
\caption{MAE and SSIM of the final inverted models for the SEG/EAGE salt example. The best value in each column is in bold.}
\label{tab:segeage}
\begin{tabular}{lcc}
\hline
Method & MAE (m/s) & SSIM \\
\hline
Conventional FWI & 347.34 & 0.573 \\
DiffFWI & 330.22 & 0.637 \\
DPDiffFWI: Strategy 1 & \textbf{104.50} & \textbf{0.844} \\
DPDiffFWI: Strategy 2 & 299.77 & 0.673 \\
\hline
\end{tabular}
\end{table}

The quantitative metrics in Table~\ref{tab:segeage} echo the Overthrust ranking, though the complexity of this model degrades every metric. Conventional FWI and DiffFWI again perform similarly, with SSIM below $0.65$ and MAE above $330$~m/s. Strategy~1 cuts the MAE to $104.5$~m/s, about a third of the conventional-FWI value, and raises the SSIM to $0.844$. Strategy~2 again lands between the baselines and Strategy~1, at an MAE of $299.8$~m/s and an SSIM of $0.673$. The gap between the two strategies is wider here than for the Overthrust model, reflecting how much the strong prior of Strategy~1 helps when the target contains a large, sharply bounded structure that the weak single-step prior can only partially recover.

\subsection{Out-of-distribution test: Marmousi model}

\begin{figure}[htbp] 
\centering
\includegraphics[width=1\textwidth]{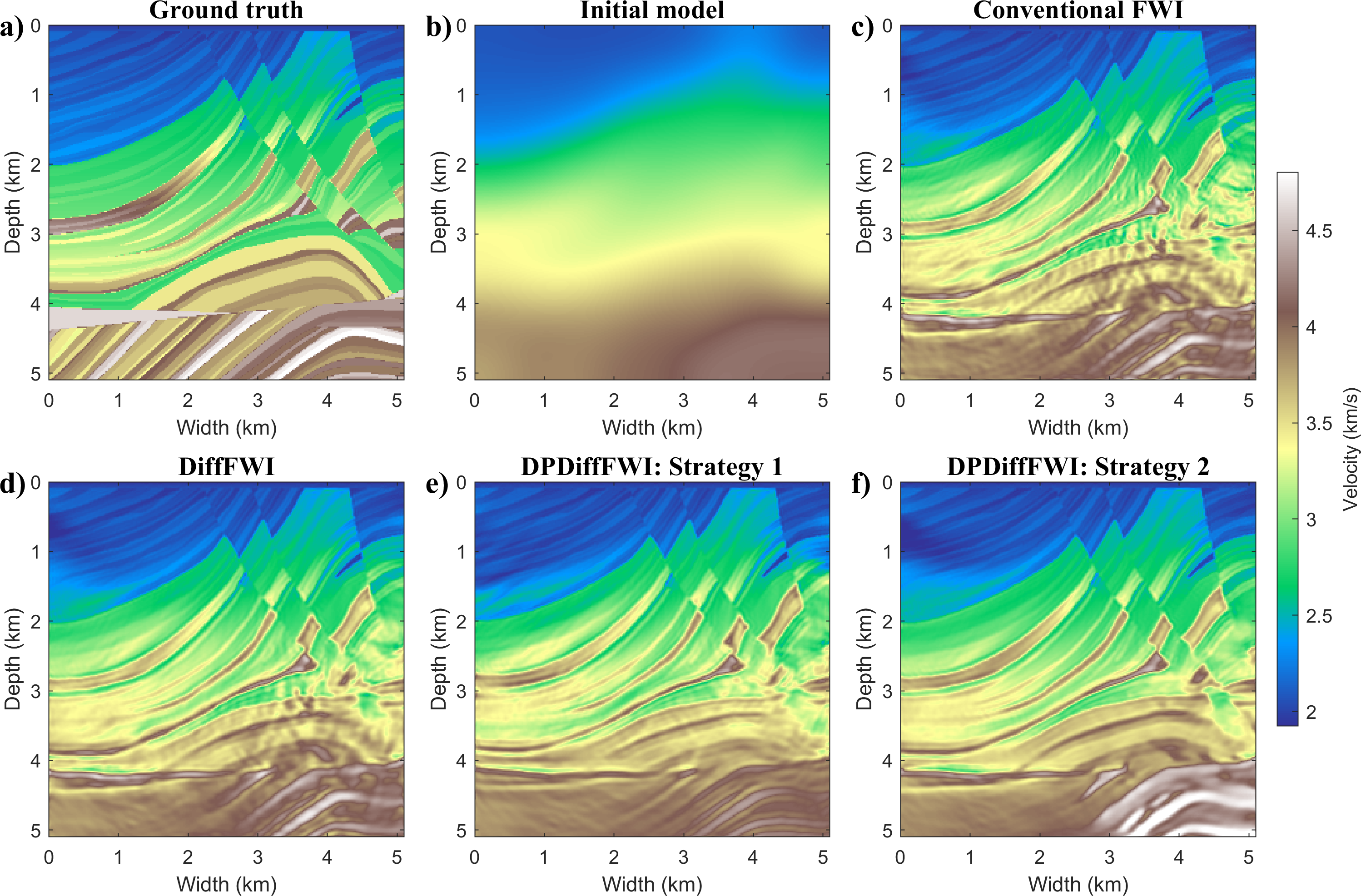}
\caption{Inversion results for the Marmousi example. (a) The true model. (b) The initial model. (c) Conventional FWI. (d) Conventional DiffFWI. (e) DPDiffFWI with Strategy 1. (f) DPDiffFWI with Strategy 2. }
\label{fig5}
\end{figure}

The two examples above are drawn from the training distribution of the prior. To probe the opposite regime, we now invert the Marmousi model (Figure~\ref{fig5}a), whose finely layered, steeply dipping structure differs substantially from the models the diffusion prior was trained on, making this an out-of-distribution target. The inversion is again started from the smooth model in Figure~\ref{fig5}b.

\begin{figure}[htbp] 
\centering
\includegraphics[width=1\textwidth]{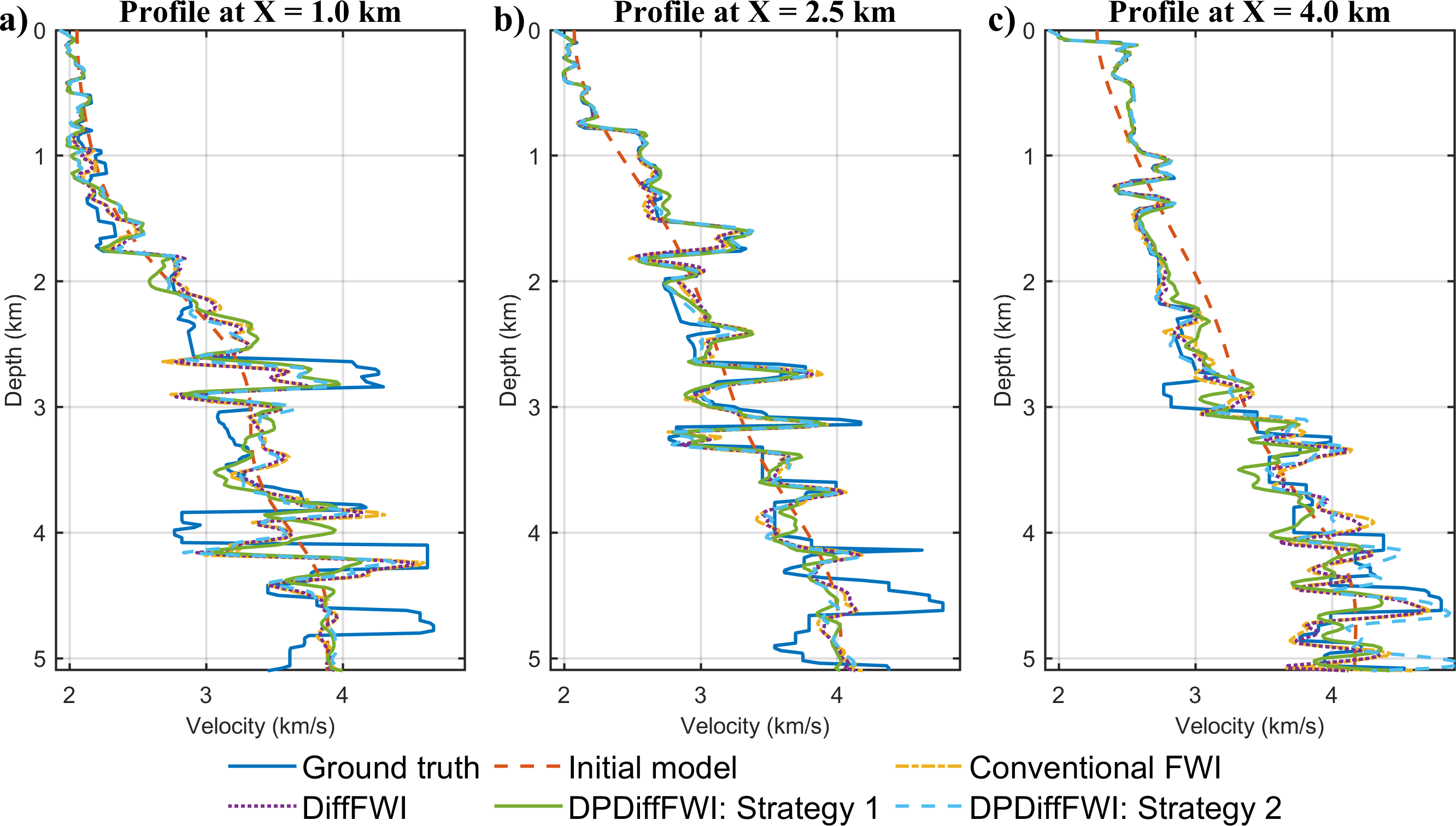}
\caption{Vertical velocity profiles extracted from the Marmousi inversion results at (a) $X = 1.0$~km, (b) $X = 2.5$~km, and (c) $X = 4.0$~km. Each panel compares the ground truth, the initial model, conventional FWI, conventional DiffFWI, DPDiffFWI with Strategy 1, and DPDiffFWI with Strategy 2.}
\label{fig6}
\end{figure}

The ranking of the methods changes notably in this setting. In the two in-distribution examples, Strategy~1 was the clear winner, but here it loses that advantage. As Figure \ref{fig5}e shows, its recovered model is visually plausible but no longer the most faithful, and in places its deep structure drifts away from the true layering. Strategy~2 (Figure \ref{fig5}f), by contrast, gives the model closest to the ground truth, although its advantage over conventional DiffFWI (Figure \ref{fig5}d) is small. Both improve on conventional FWI (Figure \ref{fig5}c), whose deep section is the noisiest. Compared with the other methods, Strategy~2 shows somewhat sharper layer boundaries and less residual noise, particularly in the deep section, where the other methods leave scattered artifacts. The profiles in Figure \ref{fig6} show that these differences are modest. At $X = 1.0$~km  (Figure \ref{fig6}a) and $X = 2.5$~km (Figure \ref{fig6}b), the four inversions are nearly indistinguishable, while at $X = 4.0$~km (Figure \ref{fig6}c), Strategy~2 best matches the deep high-velocity peaks. Overall, the four methods lie close together on this out-of-distribution target, with Strategy~2 holding a small but consistent edge.

\begin{table}[t]
\centering
\caption{MAE and SSIM of the final inverted models for the out-of-distribution Marmousi example. The best value in each column is in bold.}
\label{tab:marmousi}
\begin{tabular}{lcc}
\hline
Method & MAE (m/s) & SSIM \\
\hline
Conventional FWI & 190.49 & 0.609 \\
DiffFWI & 187.00 & 0.635 \\
DPDiffFWI: Strategy 1 & 193.04 & 0.650 \\
DPDiffFWI: Strategy 2 & \textbf{180.43} & \textbf{0.662} \\
\hline
\end{tabular}
\end{table}

Table~\ref{tab:marmousi} confirms this reversal quantitatively. Strategy~2 attains the lowest MAE ($180.4$~m/s) and the highest SSIM ($0.662$), slightly ahead of DiffFWI ($187.0$~m/s, $0.635$) and clearly better than conventional FWI ($190.5$~m/s, $0.609$). Strategy~1, however, records the highest MAE of all four methods ($193.0$~m/s), marginally worse even than conventional FWI, although its SSIM ($0.650$) remains competitive. The absolute spread among the methods is small compared with the in-distribution cases, which is itself telling: when the target lies far from the prior, the diffusion regularization can no longer supply the large, correct corrections it provided on the Overthrust and SEG/EAGE models.

This behavior has a clear cause rooted in the two injection styles. Strategy~1 rebuilds the entire deep model in one strong step from the shallow condition. When the target is out of distribution, that strong prior can synthesize deep velocities that are geologically reasonable but wrong for this particular model. The subsequent waveform matching then sees a large model error, produces large gradients, and the inversion is pushed off course. Strategy~2 injects the prior far more gently, one denoising reverse step at a time interleaved with frequent data-driven updates, so the prior can only nudge the model locally and the data are given ample opportunity to correct any bias it introduces. This weaker, incremental injection is what makes Strategy~2 robust to the distribution shift.

The practical message is that Strategy~1 is most effective when the prior is close to the target distribution, and that its strength becomes a liability once that assumption breaks. This places the burden on how the training set is built. On one hand, the training velocities should span as wide a range of structures as possible, so that fewer field targets fall outside the prior. On the other hand, well data can be used as a reference when synthesizing training models, steering the prior toward the true subsurface at the survey of interest. Ultimately, the value of a diffusion prior rests on how well it represents the subsurface we aim to image, and closing the gap between the two is the surest way to unlock the full benefit of the strong-prior strategy.

\section{Discussion}

Having established the behavior of the two strategies on in- and out-of-distribution targets, we now step back and examine the framework more broadly. We first clarify how our depth-progressive scheme relates to conventional whole-model diffusion-regularized full-waveform inversion (DiffFWI), which puts the gains reported above in context. We then revisit the choice, introduced in Strategy~2, between regularizing with the predicted clean model $\hat{\bm{x}}_0$ and with the reverse-transition mean, and quantify the difference. The next two subsections stress-test the framework under conditions that depart from the idealized setup of the numerical examples, namely the absence of low frequencies in the data and the presence of noise. Finally, we outline how the approach extends to three-dimensional (3D) inversion.

\subsection{Relation to conventional DiffFWI}

Both strategies in the proposed framework can be viewed as instances of the alternating regularization in equation~\ref{eq:reg_update} and therefore belong to the same family as conventional whole-model DiffFWI \citep{wang2023prior, taufik2024learned}. What sets our framework apart is not the alternation itself but how the prior is defined and where it is applied. First, the prior is conditional and local in depth. Each deep patch is regenerated or corrected conditioned on the structure immediately above it, so the prior encodes not merely what velocity models look like but how their structure continues downward. A whole-model prior, in contrast, must describe the entire section at once and has no explicit mechanism for propagating reliable shallow information into the poorly constrained deep part. Second, our injection is spatially gated by the trusted shallow section, which is left untouched, so the regularization is concentrated where the data are weakest instead of being applied uniformly over a model whose reliability varies strongly with depth. These two differences are what allow the depth-progressive prior to correct deep artifacts that conventional DiffFWI leaves largely intact, as seen in the Overthrust and SEG/EAGE examples, where DiffFWI improved only marginally on conventional FWI while our strategies reduced the error considerably.

Within this shared family, the two strategies differ chiefly in the strength of the prior they inject, as outlined in the Introduction: Strategy 1 regenerates the entire deep model from the shallow condition at the end of each stage, whereas Strategy 2 nudges the model by a single reverse step. Because both strategies are interleaved with the same number of FWI iterations in our experiments, the differences between their results can be attributed to the strength of the prior rather than to how often it is applied. Conventional DiffFWI is closer to Strategy 2 in strength, since it too injects the prior through individual reverse steps, but it does so on the whole model rather than depth progressively. The in-distribution results favor the strong prior of Strategy 1, while the out-of-distribution test favors the weak prior of Strategy 2, a trade-off that we analyzed in the Marmousi example.

\begin{figure}[htbp] 
\centering
\includegraphics[width=1\textwidth]{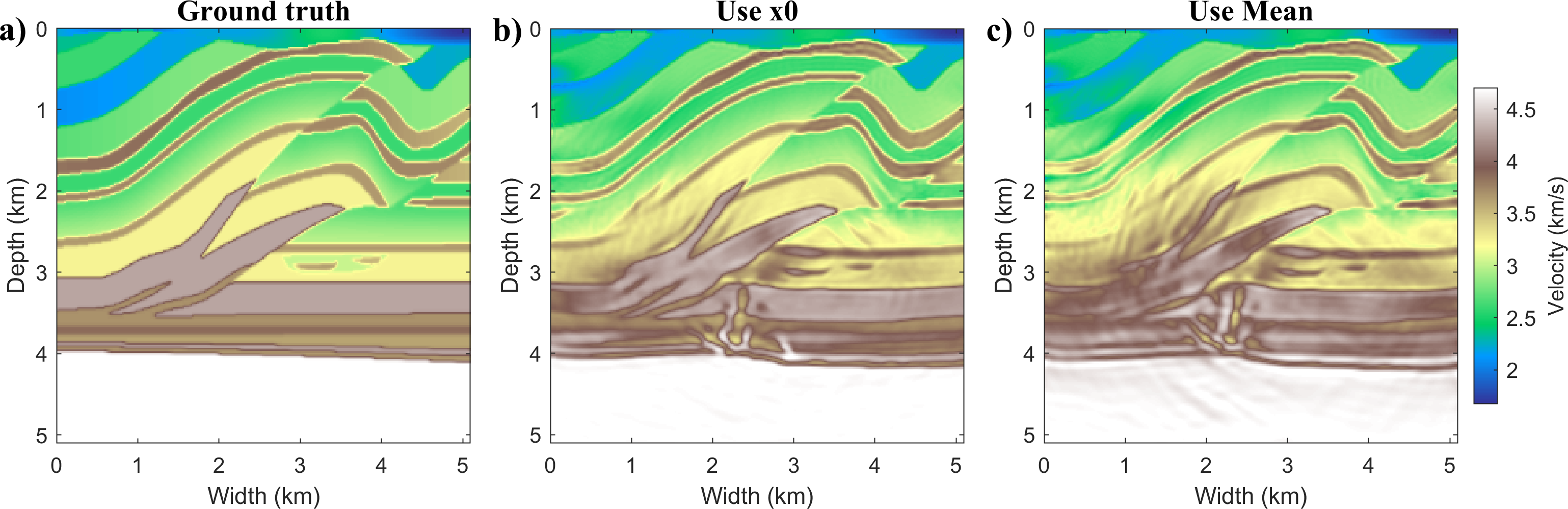}
\caption{Comparison of the two Strategy~2 update choices on the Overthrust model. (a) The true model. (b) Inversion result using the predicted clean patch $\hat{\bm{x}}_0$. (c) Inversion result using the reverse-transition mean.}
\label{fig7}
\end{figure}

\begin{figure}[htbp] 
\centering
\includegraphics[width=1\textwidth]{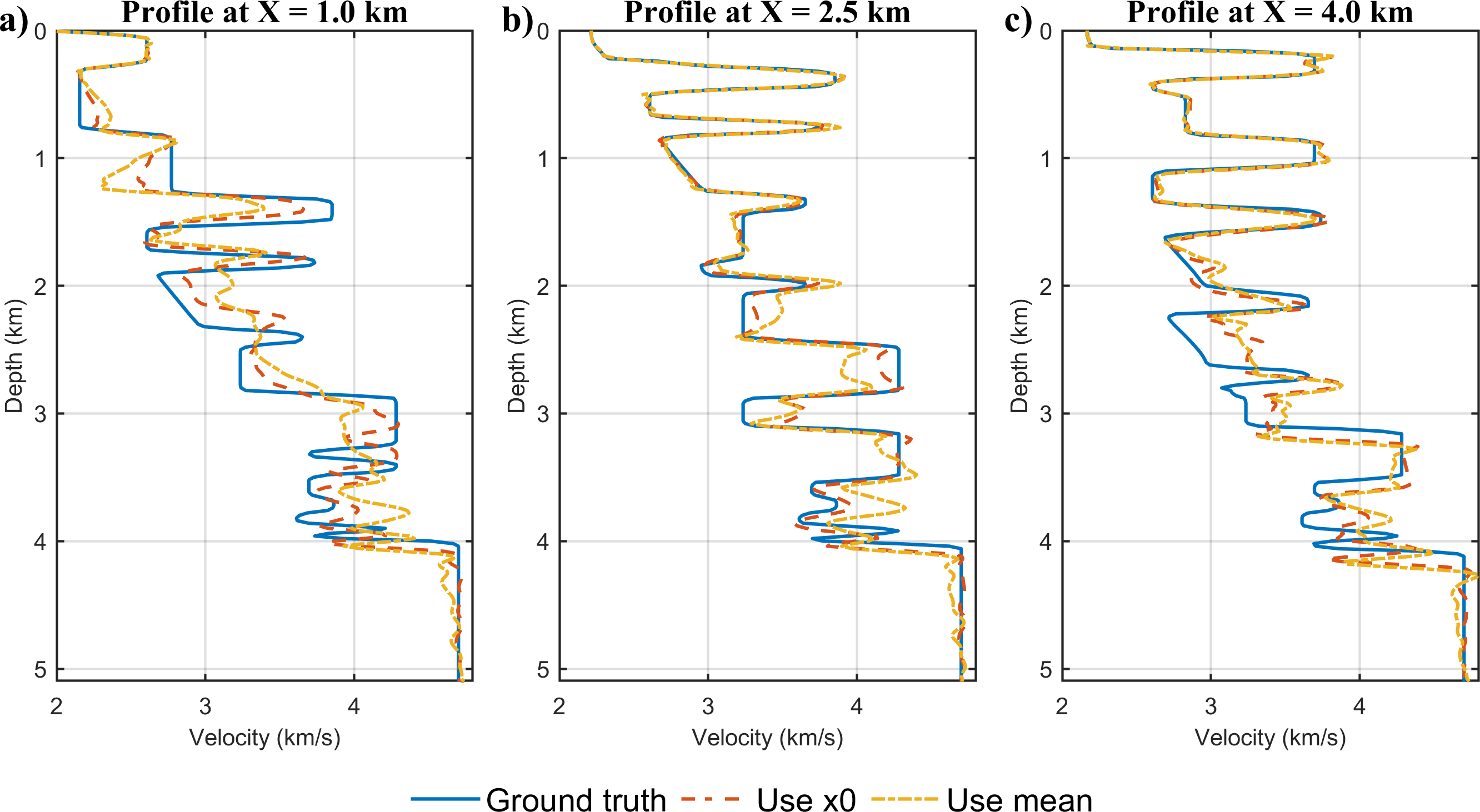}
\caption{Vertical velocity profiles of the two Strategy~2 update choices at (a) $X = 1.0$~km, (b) $X = 2.5$~km, and (c) $X = 4.0$~km. }
\label{fig8}
\end{figure}

\begin{figure}[htbp] 
\centering
\includegraphics[width=1\textwidth]{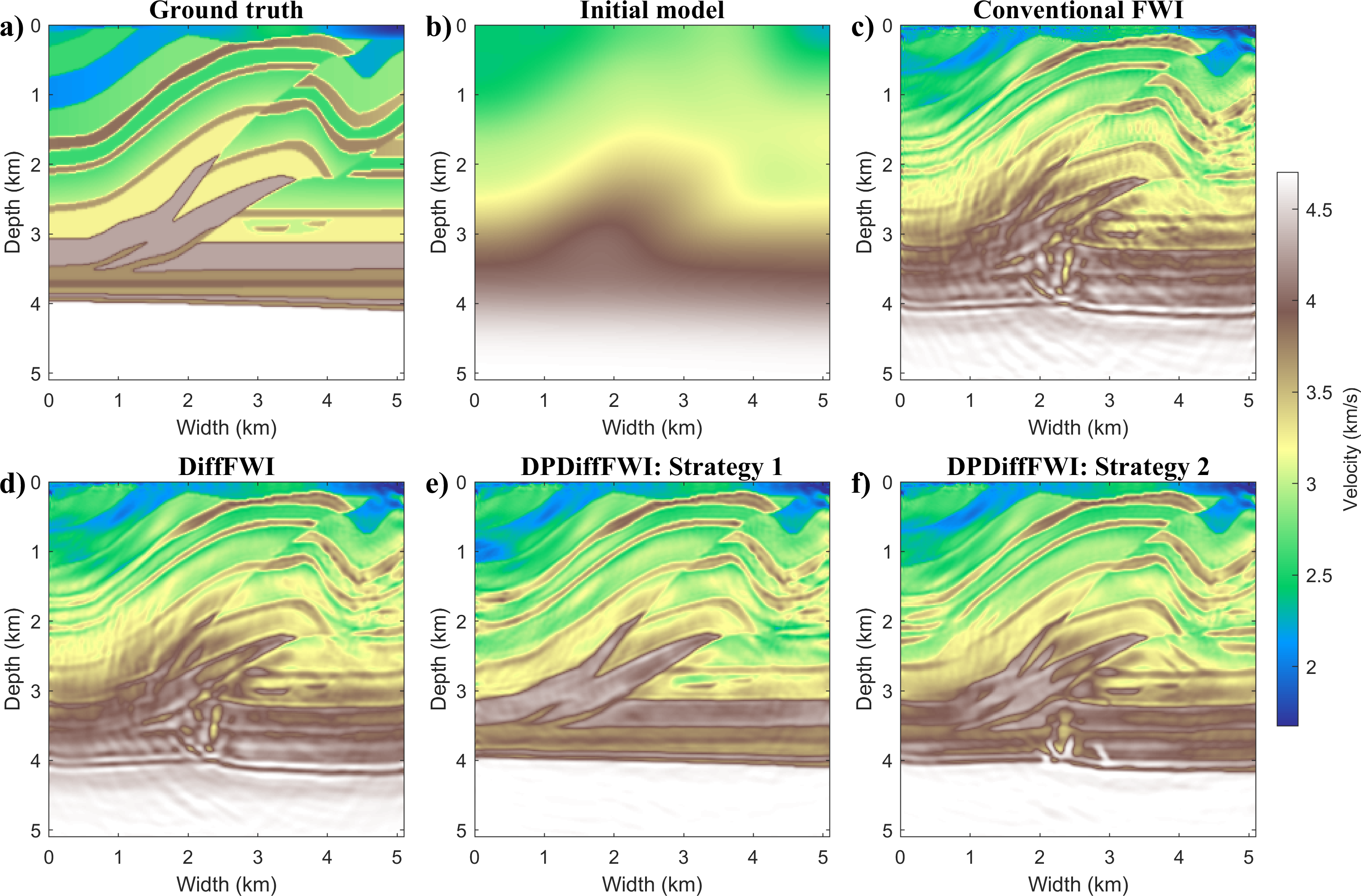}
\caption{Inversion results for the Overthrust model when frequencies below $5$~Hz are removed from the data. (a) The true model. (b) The initial model. (c) Conventional FWI. (d) DiffFWI. (e) DPDiffFWI with Strategy 1. (f) DPDiffFWI with Strategy 2. }
\label{fig9}
\end{figure}

\subsection{Regularizing with $\hat{\bm{x}}_0$ versus the reverse-transition mean}

In Strategy~2, each single reverse step can write either the predicted clean patch $\hat{\bm{x}}_0$ or the reverse-transition mean $\bm{\mu}_l$ into the regularized model, a choice we deferred to this section. We now compare the two on the Overthrust example, keeping every other setting fixed.

Figure~\ref{fig7} contrasts the two inverted models. Both recover the overall structure, but the mean-based update (Figure~\ref{fig7}c) is visibly blurrier and noisier than the $\hat{\bm{x}}_0$-based update (Figure~\ref{fig7}b): its layer boundaries are smeared, the thrust body between $2$ and $3.5$~km loses definition, and the deep section carries more residual artifacts. Using $\hat{\bm{x}}_0$ produces sharper interfaces, a cleaner thrust geometry, and a quieter deep model. The profiles in Figure~\ref{fig8} confirm this at the trace level. The two curves nearly coincide in the shallow part, but with depth the mean-based profile oscillates more strongly and strays further from the ground truth, most noticeably between $1.5$ and $3$~km at $X = 1.0$~km and between $2$ and $3.5$~km at $X = 4.0$~km, whereas the $\hat{\bm{x}}_0$ curve stays closer to the true velocity in both position and amplitude. The metrics in Table~\ref{tab:x0_vs_mean} quantify the gap: the $\hat{\bm{x}}_0$ update reaches an MAE of $127.1$~m/s and an SSIM of $0.751$, against $176.2$~m/s and $0.706$ for the mean-based update, a reduction of nearly $30\%$ in error.

This outcome is consistent with the interpretation given in the methodology. The reverse-transition mean advances the patch only from noise level $t$ to $t-1$, removing just the fraction of the estimated error that the schedule prescribes. Because the FWI patch was never actually corrupted according to that schedule, this partial step leaves a substantial and somewhat arbitrary share of the model artifacts in place. The $\hat{\bm{x}}_0$ update instead applies the full denoising strength of the network at every reverse step, projecting each patch onto the prior manifold in one move, while the interleaved FWI iterations restore the data-driven detail that a purely generative estimate would miss. The net effect is a sharper, less noisy model, which is why we adopt the $\hat{\bm{x}}_0$ update as the default in Strategy~2.

\begin{figure}[htbp] 
\centering
\includegraphics[width=1\textwidth]{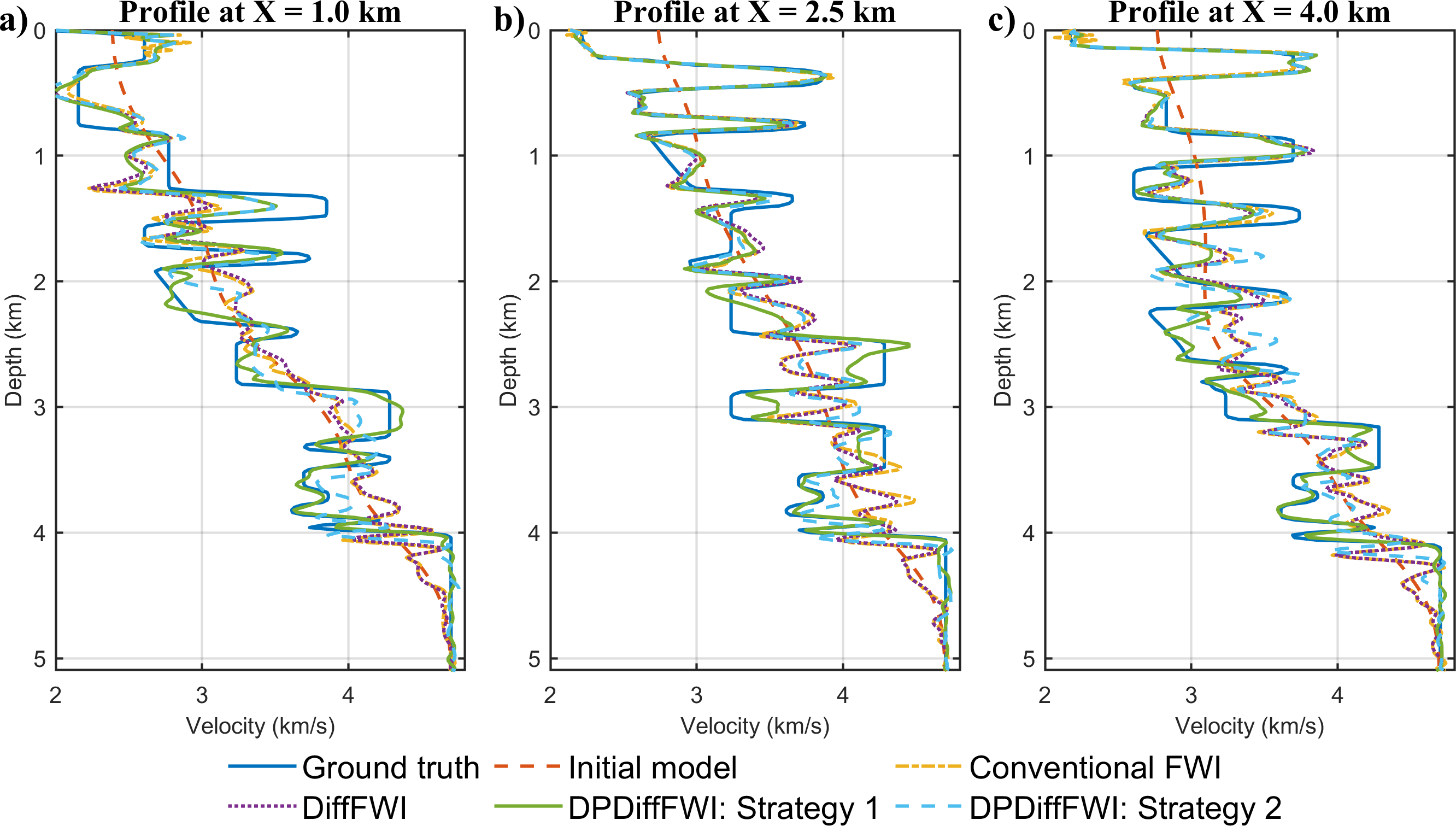}
\caption{Vertical velocity profiles of the Overthrust inversion with frequencies below $5$~Hz removed, at (a) $X = 1.0$~km, (b) $X = 2.5$~km, and (c) $X = 4.0$~km.}
\label{fig10}
\end{figure}

\begin{table}[t]
\centering
\caption{MAE and SSIM of the final Overthrust inversion for the two Strategy~2 update choices. The best value in each column is in bold.}
\label{tab:x0_vs_mean}
\begin{tabular}{lcc}
\hline
Update & MAE (m/s) & SSIM \\
\hline
Use reverse-transition mean & 176.18 & 0.706 \\
Use $\hat{\bm{x}}_0$ & \textbf{127.10} & \textbf{0.751} \\
\hline
\end{tabular}
\end{table}

\subsection{Robustness to missing low frequencies}

The examples so far assumed that low frequencies were available, which is favorable for FWI but rarely realistic for field data. Low frequencies anchor the long-wavelength model and mitigate cycle skipping, so their absence is a demanding stress test. To assess how the framework copes, we repeat the Overthrust experiment after removing all frequencies below $5$~Hz from the observed data, leaving every other setting unchanged.

Figure~\ref{fig9} shows the effect on the four inversions. Deprived of low frequencies, conventional FWI (Figure~\ref{fig9}c) suffers pronounced cycle-skipping: high-wavenumber oscillations contaminate the shallow section and the thrust body is barely discernible against the noisy background. Conventional DiffFWI (Figure~\ref{fig9}d) damps some of this noise but still fails to define the deep structure. The two proposed strategies remain far more stable. Strategy~1 (Figure~\ref{fig9}e) again reconstructs the thrust as a coherent block with sharp boundaries and a clean deep section, showing little visible degradation from the loss of low frequencies, and Strategy~2 (Figure~\ref{fig9}f) recovers a clearer structure than either baseline, though its deep section is somewhat noisier than that of Strategy~1. The profiles in Figure~\ref{fig10} corroborate this: while all methods oscillate in the shallow part where cycle skipping is strongest, the Strategy~1 curve tracks the large velocity contrasts between $2$ and $3.5$~km most faithfully, with Strategy~2 next and the two baselines deviating the most.

The metrics in Table~\ref{tab:nolowfreq} measure these observations and, more importantly, indicate the relative robustness of each method. Removing the low frequencies raises the conventional-FWI MAE from $196$ to $240$~m/s, a clear degradation driven by cycle skipping, whereas the Strategy~1 MAE rises only from $50$ to $111$~m/s and its SSIM stays high at $0.840$, keeping it the best method by a wide margin. Strategy~2 reaches an MAE of $185$~m/s, still ahead of both baselines. The depth-progressive prior thus supplies much of the long-wavelength guidance that the missing low frequencies would otherwise provide, which is precisely the regime in which a learned prior is most valuable.

\begin{table}[t]
\centering
\caption{MAE and SSIM of the final Overthrust inversion when frequencies below $5$~Hz are removed from the data. The best value in each column is in bold.}
\label{tab:nolowfreq}
\begin{tabular}{lcc}
\hline
Method & MAE (m/s) & SSIM \\
\hline
Conventional FWI & 240.29 & 0.586 \\
DiffFWI & 236.44 & 0.617 \\
DPDiffFWI: Strategy 1 & \textbf{110.72} & \textbf{0.840} \\
DPDiffFWI: Strategy 2 & 185.09 & 0.659 \\
\hline
\end{tabular}
\end{table}

\begin{figure}[htbp] 
\centering
\includegraphics[width=1\textwidth]{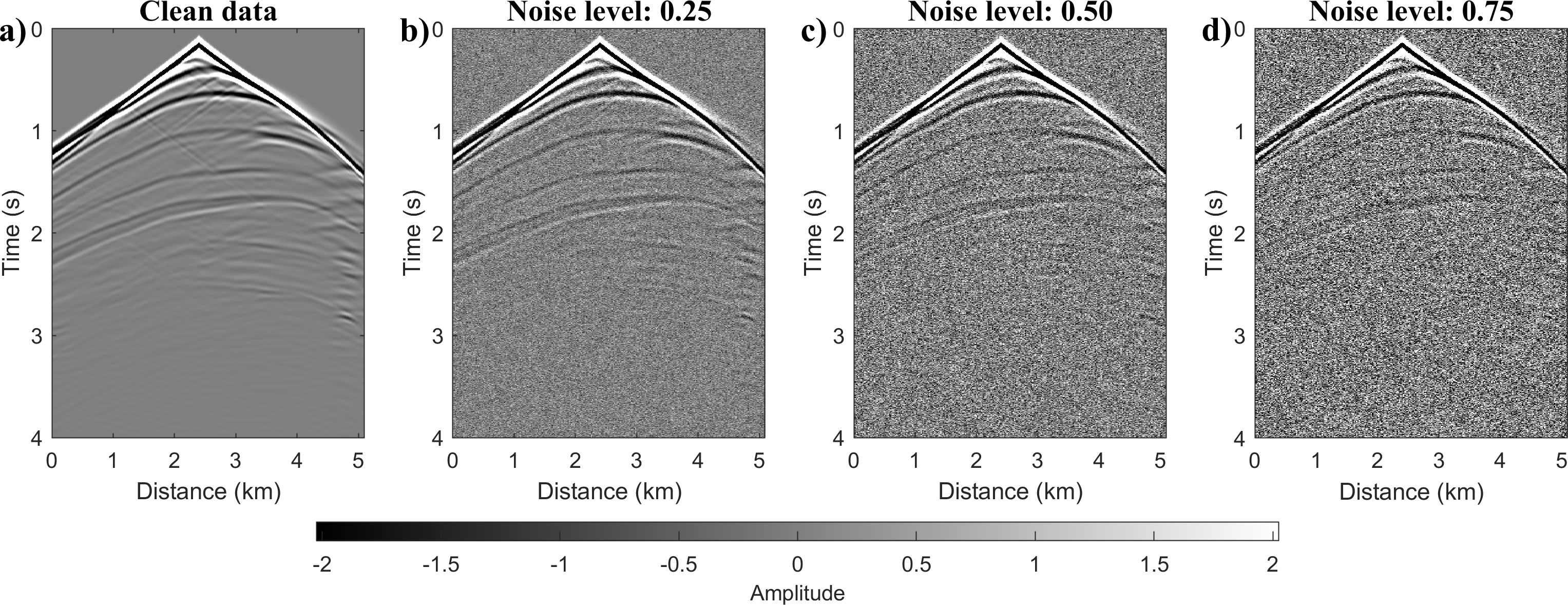}
\caption{Overthrust shot gather at different noise levels. (a) Clean data. (b) Noise level $\eta = 0.25$. (c) Noise level $\eta = 0.50$. (d) Noise level $\eta = 0.75$. }
\label{fig11}
\end{figure}

\begin{figure}[htbp] 
\centering
\includegraphics[width=1\textwidth]{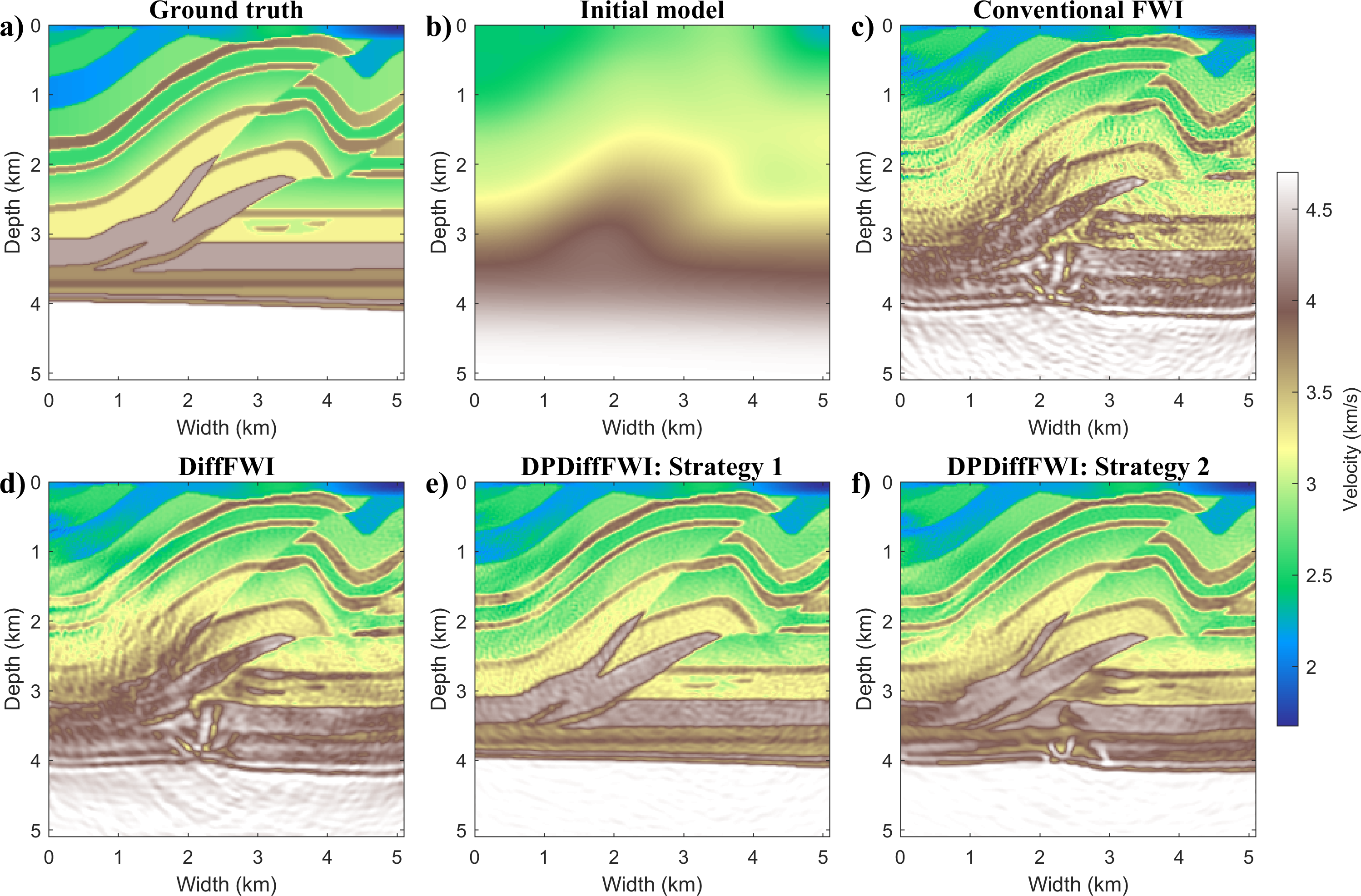}
\caption{Inversion results for the Overthrust model with noisy data at $\eta = 0.50$. (a) The true model. (b) The initial model. (c) Conventional FWI. (d) DiffFWI. (e) DPDiffFWI with Strategy 1. (f) DPDiffFWI with Strategy 2. }
\label{fig12}
\end{figure}

\begin{figure}[htbp] 
\centering
\includegraphics[width=1\textwidth]{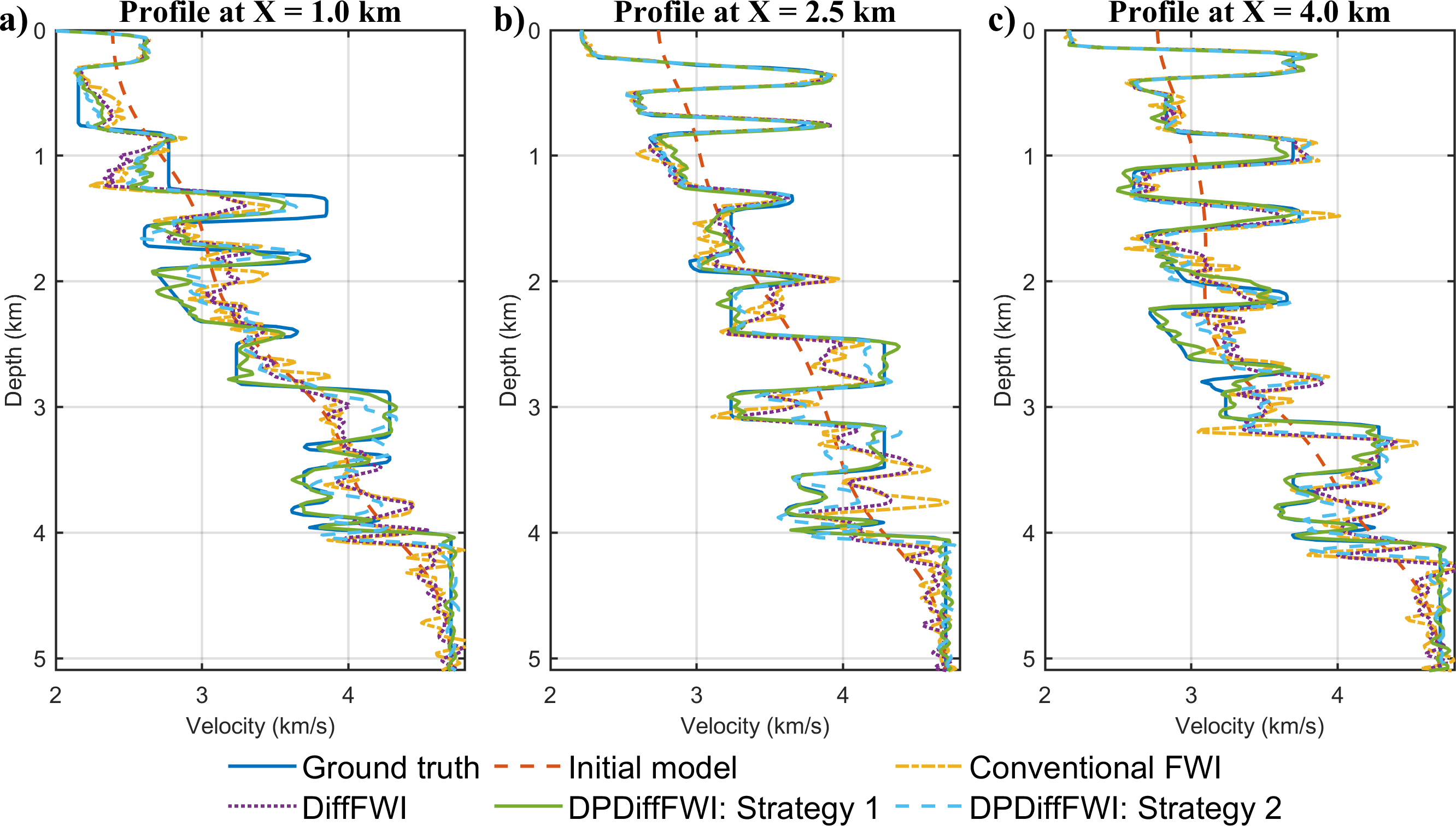}
\caption{Vertical velocity profiles of the Overthrust inversion with noisy data at $\eta = 0.50$, at (a) $X = 1.0$~km, (b) $X = 2.5$~km, and (c) $X = 4.0$~km. Each panel compares the ground truth, the initial model, conventional FWI, DiffFWI, DPDiffFWI with Strategy 1, and DPDiffFWI with Strategy 2.}
\label{fig13}
\end{figure}

\subsection{Robustness to noise}

Field data are inevitably contaminated by noise, so we now examine how the framework behaves as the data quality deteriorates. We add unfiltered random noise to the observed data according to $\bm{d}_n = \bm{d}_{\mathrm{obs}} + \eta\,\sigma(\bm{d}_{\mathrm{obs}})\,\bm{r}$, where $\bm{r}$ is standard Gaussian noise, $\sigma(\bm{d}_{\mathrm{obs}})$ is the standard deviation of the clean data, and $\eta$ is a noise level controlling the strength of the contamination. Figure~\ref{fig11} shows the Overthrust shot gather at $\eta = 0.25$, $0.50$, and $0.75$: at $\eta = 0.25$ the events remain clear against a mild background, whereas at $\eta = 0.75$ the noise is severe and only the strongest arrivals survive. We invert the Overthrust model at all three levels, keeping every other setting fixed.

Table~\ref{tab:noise} reports the metrics together with the clean-data values for reference. Every method degrades as the noise grows, but the rate of degradation differs sharply. Conventional FWI is the most sensitive to noise, its SSIM falls from $0.666$ on clean data to $0.420$ at $\eta = 0.75$, a drop of nearly $40\%$, as the noise is directly transferred to the inverted model. DiffFWI degrades more gently, and Strategy~2 more gently still. Strategy~1 is by far the most robust: its SSIM decreases only from $0.954$ to $0.831$ across the same range, and it remains the most accurate method at every noise level. Notably, its SSIM under the heaviest noise still exceeds that of conventional FWI on clean data, a striking indication of how much stability the strong prior contributes.

The model reconstructions at $\eta = 0.50$ in Figure~\ref{fig12} provide a visual comparison of the noise robustness of the different methods. Conventional FWI (Figure~\ref{fig12}c) is affected by high-wavenumber noise, and the thrust body is nearly lost in it. DiffFWI (Figure~\ref{fig12}d) suppresses part of the noise but leaves a disordered deep section. Strategy~1 (Figure~\ref{fig12}e) reconstructs the thrust as a coherent, sharply bounded block with a clean deep section and little visible noise. Strategy~2 (Figure~\ref{fig12}f) again improves on both baselines but retains somewhat more noise at depth. The velocity profiles in Figure~\ref{fig13} support these observations. Except for the shallow oscillations caused by noise, the profile obtained with Strategy~1 most closely follows the large velocity contrasts in the deep section. Strategy~2 provides the second-best result, whereas the profiles obtained with conventional FWI and DiffFWI show larger deviations from the reference model.

This robustness is a natural consequence of the framework. The learned prior only admits models that resemble geologically plausible velocity structures, so noise-induced perturbations, which do not, are rejected at each regularization step. The stronger the prior, the more thoroughly such perturbations are removed, which is why the full-regeneration strategy withstands noise best.

\begin{table}[t]
\centering
\caption{MAE (m/s) and SSIM of the final Overthrust inversion at increasing noise levels $\eta$, with the clean-data results included for reference. The best value in each column is in bold.}
\label{tab:noise}
\begin{tabular}{lcccccccc}
\hline
& \multicolumn{2}{c}{Clean} & \multicolumn{2}{c}{$\eta=0.25$} & \multicolumn{2}{c}{$\eta=0.50$} & \multicolumn{2}{c}{$\eta=0.75$} \\
Method & MAE & SSIM & MAE & SSIM & MAE & SSIM & MAE & SSIM \\
\hline
Conventional FWI & 196.32 & 0.666 & 200.43 & 0.622 & 213.71 & 0.521 & 237.41 & 0.420 \\
DiffFWI & 191.43 & 0.696 & 193.65 & 0.679 & 198.35 & 0.636 & 209.64 & 0.566 \\
DPDiffFWI: Strategy 1 & \textbf{50.20} & \textbf{0.954} & \textbf{57.48} & \textbf{0.932} & \textbf{62.03} & \textbf{0.898} & \textbf{74.99} & \textbf{0.831} \\
DPDiffFWI: Strategy 2 & 127.10 & 0.751 & 131.11 & 0.739 & 136.80 & 0.713 & 148.42 & 0.660 \\
\hline
\end{tabular}
\end{table}

\subsection{Extension to 3D inversion}

All experiments in this paper are two-dimensional (2D), but nothing in the framework is inherently restricted to two dimensions, and the extension to 3D FWI is conceptually straightforward. The alternating scheme of equation~\ref{eq:reg_update} is dimension-agnostic: the FWI update already operates on the full 3D model in production settings, and the diffusion regularization simply supplies a depth-progressive prior for the 3D volume.

A particularly attractive route avoids training a full 3D diffusion model altogether. In our earlier work, we showed that a 2D diffusion network can build a 3D velocity volume in the same autoregressive-in-depth manner used here, by mapping the depth dimension of each 3D patch to the channel dimension of a standard 2D U-Net \citep{cheng2026diffvmb3d}. The two ideas combine naturally: the 3D FWI model is regularized by this depth-as-channel prior patch by patch, so that both the inversion and the prior operate shallow-to-deep. Reusing a 2D network in this way sidesteps the substantial memory and compute cost of a full 3D diffusion model. Between the two strategies, the single-reverse-step strategy is the more natural starting point in this setting, since it needs only one network evaluation per patch per regularization event and no ensemble averaging, keeping the additional cost relative to conventional FWI modest even for large volumes. We regard such a 3D implementation, validated on field data, as the natural next step for this line of work.

\section{Conclusions}

We proposed a depth-progressive diffusion regularization framework for full-waveform inversion (FWI) that injects a learned prior adhering to the natural shallow-to-deep convergence of FWI. Rather than regularizing the whole model uniformly, the framework conditions each deep patch on the trusted shallow structure above it and regenerates or corrects the model from top to bottom, protecting the data-constrained shallow section while concentrating the prior where the data are weakest. We developed two realizations of this idea: a stage-wise strategy that fully regenerates the deep model from a growing shallow anchor, and an interleaved strategy that applies a single reverse step to each patch, for which we found that regularizing with the predicted clean model is preferable to using the reverse-transition mean. Numerical tests on the Overthrust and SEG/EAGE models showed that both strategies substantially outperform conventional FWI and conventional whole-model diffusion-regularized FWI on in-distribution targets, with the strong-prior strategy reducing the model error several-fold. On the out-of-distribution Marmousi model, the ranking reversed: the weak, incremental strategy proved more robust, while the strong prior could bias the deep model when the target lies far from the training distribution. Future work will extend the approach to three-dimensional inversion, building on our two-dimensional depth-progressive prior applied slice by slice, and to field-data applications.

\section{\textbf{Code and Data Availability}}
The data and accompanying codes that support the findings of this study are available at: \url{https://github.com/DeepWave-KAUST/DPDiffFWI2D-pub}

\bibliographystyle{unsrtnat}
\bibliography{references}

\end{document}